\RequirePackage{fix-cm}
\documentclass[11pt]{iopjournal}
\usepackage{amsmath,amssymb,amsthm,booktabs}

\newtheorem{proposition}{Proposition}
\hypersetup{
  pdftitle={Periapsis precession as a probe of the radial charge distribution in a regular black hole},
  pdfsubject={Exterior orbital frequencies, near-degeneracy and charge-width sensitivity},
  linkcolor=blue!48!black, citecolor=blue!48!black, urlcolor=blue!48!black
}

\fancyhfoffset[L]{0pt}
\makeatletter
\if@anonymous
  \hypersetup{pdfauthor={}}
\else
  \hypersetup{pdfauthor={Haoyu Wang, Wenjun Guo and Chen Wu}}
\fi
\makeatother
\renewcommand{\articletype}[1]{\par\noindent
  {\small\sffamily\bfseries\MakeUppercase{#1}}\par\medskip}
\allowdisplaybreaks[1]
\newcommand{\Aps}{\mathcal{A}}
\newcommand{\Qb}{\bar Q}
\newcommand{\epsp}{\epsilon}
\newcommand{\erf}{\operatorname{erf}}
\newcommand{\erfc}{\operatorname{erfc}}
\newcommand{\dd}{\mathrm{d}}
\newcommand{\Gm}{\mathrm{G}}
\newcommand{\Rm}{\mathrm{RN}}
\newcommand{\Cm}{\mathrm{C}}
\newcommand{\xp}{x_{\rm p}}
\newcommand{\xa}{x_{\rm a}}
\newcommand{\xs}{x_{\rm s}}
\newcommand{\rp}{r_{\rm p}}
\newcommand{\ra}{r_{\rm a}}
\newcommand{\Mb}{M_{\rm b}}
\newcommand{\pt}{p_\perp}

\begin{document}
\articletype{Research Paper}

\title{Periapsis precession as a probe of the radial charge distribution in a regular black hole}

\author{Haoyu Wang$^1$, Wenjun Guo$^2$ and Chen Wu$^{3,*}$}

\affil{$^1$School of Mathematical Sciences, Zhejiang Normal University, Jinhua 321004, China}

\affil{$^2$School of Physics, University of Shanghai for Science and Technology, Shanghai 200093, China}

\affil{$^3$Xingzhi College, Zhejiang Normal University, Jinhua 321004, China}

\affil{$^*$Author to whom any correspondence should be addressed.}

\email{wuchenoffd@gmail.com}


\begin{abstract}
We ask what periapsis precession reveals about the radial charge distribution of a black hole once its mass and total charge are known. 
We study minimally coupled neutral and charged particles in a regular geometry with Gaussian mass and charge profiles inspired by noncommutative geometry. 
The transverse stress required for electric force balance restores the angular Einstein equation while preserving the metric and electric field. 
We prove a uniform bound on the difference in periapsis advance from the classical Reissner--Nordstr\"om (RN) prediction at matched turning radii.
For mass $M$, charge $Q=0.25M$ and common width $w=0.5M$, the difference is below $0.0073^\circ$ per radial cycle for periapses of at least $4.5M$, apoapses of at least $24M$ and specific charges between $-0.5$ and $+0.5$. 
This dynamical near-degeneracy follows from the small exterior tails of both profiles and the constraints at the turning points. Near the separatrix, the advance depends logarithmically on the gap between the periapsis and the unstable circular orbit. 
For specific charge $+0.5$ and apoapsis $24M$, increasing the charge width by $1\%$ at fixed mass, charge and mass width adds $0.01483^\circ$ per cycle at a periapsis $10^{-4}M$ above the RN separatrix. 
The electric force dominates this response, which accumulates to one degree in 68 identical radial cycles. 
At the same radii the metric accounts for most of the $-21.05^\circ$ difference between the initial Gaussian and RN advances. 
A frequency fit for a neutral secondary shows how closely a small change in periapsis can mimic charge broadening in an eccentric inspiral.
\end{abstract}

\section{Introduction}
\label{sec:intro}
A black hole's electric field changes the motion of a neutral particle through spacetime curvature. 
A charged particle also feels the electric force directly. Either effect can change the angle swept out between successive periapses. 
Classical Reissner--Nordstr\"om (RN) spacetime provides analytic solutions for charged-particle motion~\cite{Grunau2011}, a benchmark for circular-orbit stability~\cite{Schroven2021}, and a setting for perturbative calculations of periapsis precession~\cite{WangJia2024}.
We ask how much additional information about the \emph{radial distribution} of charge this angle can carry when the mass and charge measured at infinity are fixed.

The distinction between total charge and charge distribution is particularly clear in two examples. At fixed turning radii, charging the black hole can change a neutral particle's advance by more than $80^\circ$ per cycle, while the difference from RN at the same charge is about $10^{-3}$ degrees. 
Close to the threshold for plunge, even a small change in the distribution can accumulate a substantial phase. 
We seek a quantitative criterion that explains both behaviours.

Nicolini, Smailagic, and Spallucci introduced a Gaussian mass density inspired by noncommutative geometry into the Schwarzschild problem~\cite{Nicolini2006}.
Nozari and Akhshabi studied its effect on perihelion precession~\cite{NozariAkhshabi2007}. 
Xi, Wu, and Guo studied timelike and null geodesics in this geometry~\cite{Xi2024}. 
The horizon-crossing orbit in the left panel of their Fig.~3 shows retrograde precession. 
We adopt its specific energy and angular momentum as a benchmark for motion through the source region.

Ansoldi \textit{et al.}\ obtained the four-dimensional charged geometry for mass and charge profiles with a common Gaussian scale~\cite{Ansoldi2007}. Spallucci \textit{et al.}\ extended this construction to higher dimensions~\cite{Spallucci2009}. 
Alka\c{c}, Mesta, and \"Unal showed that the original matter prescription together with the usual Maxwell stress leaves the angular Einstein equations unsatisfied~\cite{Alkac2026}. 
They supplied the transverse stress that balances the electric force on the extended charge.
We use this conserved effective source and verify the angular equation in the mass and charge conventions of the orbit calculation. 
The additional stress changes the local energy conditions while preserving the metric and electric field seen by a minimally coupled probe.

Ding and Jing studied lensing by the charged geometry~\cite{Ding2011}. 
In their treatment of charged-particle motion, Bhar \textit{et al.}\ used a Coulomb coupling proportional to $q_{\rm p}Q/r$ [Eq.~(24) of Ref.~\cite{Bhar2015}]. 
The distributed Maxwell source instead gives a potential proportional to $Q\erf[r/(2\sqrt{\theta})]/r$. 
We evaluate both probe couplings in the same metric to isolate the direct electric effect. 
To vary the charge profile independently, we then extend the single-width model to two Gaussian scales. 
At fixed ADM mass, total charge, and mass width, the electric field and the geometry respond together to a change in charge width.

We match exterior orbits at the same two areal turning radii to hold the sampled radial interval fixed. For horizon-crossing cycles we keep the integrals of motion of the reference orbit in Ref.~\cite{Xi2024}. 
We also move the exterior periapsis toward the separatrix between bound and plunging motion at fixed apoapsis. 
The accumulated azimuth grows logarithmically there, as in Schwarzschild~\cite{Cutler1994}. 
The limiting RN orbit winds around an unstable circular orbit~\cite{MisraLevin2010}. 
Its location gives a quantitative way to distinguish sensitivity to the small-radius electric field from sensitivity to orbital criticality. 
In Sec.~\ref{sec:degeneracy} we prove a uniform bound for a continuous family of exterior orbits and relate it to black hole uniqueness. 
The proof separates the small source tails from the effects of fitting the orbital constants.
Section~\ref{sec:observables} gives the number of cycles needed to reach a specified phase difference, then tests how much of the signal remains after fitting the periapsis. 
Appendices~\ref{app:num} and \ref{app:bounds} contain the numerical checks and the estimates used in the proof.

\begin{figure}[tp]
\centering\includegraphics[width=.96\textwidth]{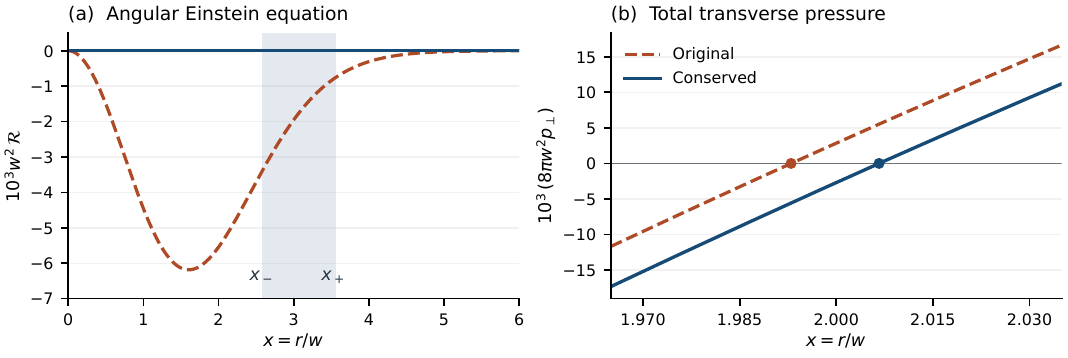}
\caption{Force balance for the Gaussian source at $\mu=2$, $\Qb=0.5$. Dashed curves
use the original stress prescription and solid curves include the interaction stress.
(a) Angular residual ${\cal R}=G^\vartheta{}_\vartheta-8\pi\pt$. The solid curve
vanishes identically by Eq.~\eqref{eq:interaction}. The shaded band lies between the
horizons. (b) Total transverse pressure near $x=2$. Dots mark the zero of each
pressure.}
\label{fig:source}
\end{figure}

\section{Geometry, electric field, and force balance}
\label{sec:source}
\subsection{Mass and charge measured at infinity}

We work in units with $G=c=4\pi\varepsilon_0=1$ and use the signature \mbox{$(-+++)$}. 
We write the static, spherically symmetric metric in terms of the areal radius $r$ as
\begin{equation}
 \begin{aligned}
 \dd s^2&=-f(r)\,\dd t^2+\frac{\dd r^2}{f(r)}+ r^2\dd\Omega^2,\\
 f(r)&=1-\frac{2m(r)}{r}.
 \end{aligned}
 \label{eq:ansatz}
\end{equation}
The mass function $m(r)$ includes both matter and electric field energy. 
Its limit $M=m(\infty)$ is the ADM mass. 
We normalize the total charge $Q$ so that the RN metric contains the term $+Q^2/r^2$.

In the Gaussian model~\cite{Ansoldi2007}, the mass and charge profiles initially share a width $w=\sqrt{\theta}$.
For $x=r/w$, we define
\begin{equation}
 \begin{aligned}
 g_w(r)&=\frac{e^{-r^2/(4w^2)}}{(4\pi w^2)^{3/2}}, & h(x)&=\erf(x/2),\\
 H(x)&=h(x)-\frac{x}{\sqrt{\pi}}e^{-x^2/4},  & q(r)&=QH(x).
 \end{aligned}
 \label{eq:profiles}
\end{equation}
Since $H(x)=4\pi\int_0^r s^2g_w(s)\,\dd s$, the function $q(r)$ gives the charge enclosed by a sphere of radius $r$, with $q(\infty)=Q$.

We take $A=-\Phi\,\dd t$, $F=\dd A$, and $\Phi(\infty)=0$.
For a Gaussian current $J=J^t\partial_t$ with $J^t=Qg_w(r)$, Maxwell's equation 
$\nabla_\nu F^{\mu\nu}=4\pi J^\mu$ gives
\begin{equation}
 q'=4\pi r^2J^t,\qquad \mathcal E=-\Phi'=\frac{q(r)}{r^2}.
 \label{eq:maxwell}
\end{equation}
Primes denote derivatives with respect to $r$ in this section.
Here $J^t$ is a coordinate component of the current, and $\mathcal E$ is the radial electric field measured by a static exterior observer. 
The field at $r$ depends on the enclosed charge. 
Integrating the field from $r$ to infinity gives
\[
 \Phi_{\Gm}(x)=\int_r^\infty \frac{q(s)}{s^2}\,\dd s= \frac{Q}{r}h(x).
\]

Let $\rho_{\rm m}=\Mb g_w(r)$ be the material energy density and $u=\mathcal E^2/(8\pi)$ the energy density of the electric field. 
Integrating the $tt$ component of Einstein's equations from the center to infinity gives the two contributions to $M$,
\begin{equation}
 \begin{aligned}
 m'(r)&=4\pi r^2\rho_{\rm m}+\frac{q(r)^2}{2r^2}, \qquad m(0)=0,\\
 U_{\rm em}&=\int_0^\infty\frac{q(r)^2}{2r^2}\,\dd r= \frac{Q^2}{2\sqrt{2\pi}\,w},\\
 M&=\Mb+U_{\rm em}.
 \end{aligned}
 \label{eq:budget}
\end{equation}
For $w/M=0.5$ and $Q/M=0.25$, the material fraction is $\Mb/M=0.9750661$. 
At fixed $M$, a decrease in field energy requires an equal increase in $\Mb$. 
We use this relation when varying the charge width in Sec.~\ref{sec:width}.

We follow the ADM mass convention of Ref.~\cite{Ansoldi2007}.
The Gaussian mass parameter in Ref.~\cite{Alkac2026} corresponds to $\Mb$ here. 
Matching the RN term $Q_{\rm ref}^2/(4\pi r^2)$ in that work to $Q^2/r^2$ gives 
$Q_{\rm ref}=\sqrt{4\pi}\,Q$.

In terms of $\mu=M/w$ and $\Qb=Q/w$, the metric functions and potentials of the Gaussian (G) and RN models are
\begin{equation}
 \begin{aligned}
 C(x)&=h(x)^2+\frac{x}{\sqrt{2\pi}} \big[H(x)-\erf(x/\sqrt{2})\big],\\
 f_{\Gm}(x)&=1-\frac{2\mu H(x)}{x}+ \frac{\Qb^2 C(x)}{x^2},\\
 f_{\Rm}(x)&=1-\frac{2\mu}{x}+\frac{\Qb^2}{x^2},\\
 \Phi_{\Gm}(x)&=\frac{\Qb}{x}h(x),\qquad \Phi_{\Rm}(x)=\frac{\Qb}{x}.
 \end{aligned}
 \label{eq:metric}
\end{equation}
For RN, $w$ serves only as a common unit of length. 

Near the Gaussian center, $q(r)=O(r^3)$ and $\mathcal E=O(r)$. Hence $u=O(r^2)$, and the leading correction to the metric comes from the material density,
\[
 f_{\Gm}(x)=1-\frac{8\pi}{3}\rho_{\rm m}(0)r^2+O(r^4).
\]
Far from the source, both the potential and the field approach their Coulomb values exponentially fast.
For $Q\neq 0$ and $x>0$, their fractional deviations satisfy
\begin{equation}
 \begin{aligned}
 1-\frac{\Phi_{\Gm}}{\Phi_{\Rm}} &= \erfc(x/2)<\frac{2}{\sqrt{\pi}\,x}e^{-x^2/4},\\
 1-\frac{\mathcal E}{Q/r^2}&= 1-H(x)=\erfc(x/2)+\frac{x}{\sqrt{\pi}}e^{-x^2/4}.
 \end{aligned}
 \label{eq:tail}
\end{equation}

\subsection{Transverse stress and electric force balance}
\label{sec:stress}
Once the mass equation fixes $f(r)$, the angular Einstein equation determines the transverse pressure. 
For the metric in Eq.~\eqref{eq:ansatz}, the Einstein tensor has components
\begin{equation}
 G^t{}_t=G^r{}_r=-\frac{2m'}{r^2},\qquad G^\vartheta{}_\vartheta=G^\varphi{}_\varphi= -\frac{m''}{r}.
 \label{eq:einstein}
\end{equation}
Write $T^\mu{}_\nu=\operatorname{diag}(-\rho,p_r,\pt,\pt)$ with $\rho=\rho_{\rm m}+u$. Equation~\eqref{eq:einstein} implies $p_r=-\rho$. 
Differentiating $m'=4\pi r^2\rho$ and substituting into the angular equation gives
\begin{equation}
 \pt=-\rho-\frac{r}{2}\rho'.
 \label{eq:angular}
\end{equation}

The essential point is that the enclosed charge varies with radius. 
Differentiating $u=q^2/(8\pi r^4)$ gives
\[
 -u-\frac{r}{2}u'=u-\frac{q q'}{8\pi r^3}.
\]
The first term is the usual Maxwell transverse pressure. 
The second term accounts for the variation in $q(r)$ and vanishes wherever $q'=0$.

For a Gaussian material density, the transverse pressure in the absence of electric forces is
\[
 \pt^{(0)}=-\rho_{\rm m}-\frac{r}{2}\rho_{\rm m}'=\rho_{\rm m}\left(\frac{r^2}{4w^2}-1\right).
\]
Using $\pt^{(0)}+u$ for the charged source leaves the same residual in both angular components~\cite{Alkac2026},
\begin{equation}
 \begin{aligned}
 \mathcal R_{\rm old}&\equiv G^\vartheta{}_\vartheta-8\pi(\pt^{(0)}+u)\\
   &=-\frac{q q'}{r^3}=-4\pi r J^t\mathcal E.
 \end{aligned}
 \label{eq:residual}
\end{equation}
The residual is proportional to the electric force density $J^t\mathcal E$ acting on the charged matter.

Alka\c{c}, Mesta, and \"Unal~\cite{Alkac2026} identified the stress needed to balance this force [see Eq.~(35) of arXiv:2507.16780v3]. 
We retain the standard Maxwell tensor $\operatorname{diag}(-u,-u,u,u)$ and include the interaction stress in the material pressure,
\begin{equation}
 \begin{aligned}
 p_{r,\rm m}&=-\rho_{\rm m},\qquad \pt^{\rm m}=\pt^{(0)}+p_{\rm int},\\
 p_{\rm int}&=-\frac{q q'}{8\pi r^3}= -\frac{r}{2}J^t\mathcal E.
 \end{aligned}
 \label{eq:interaction}
\end{equation}
Since $8\pi p_{\rm int}=\mathcal R_{\rm old}$, the total pressure $\pt=\pt^{\rm m}+u$ satisfies Eq.~\eqref{eq:angular}.

Radial force balance gives the same stress. 
The identity $\rho_{\rm m}+p_{r,\rm m}=0$ eliminates the term proportional to $f'/f$ from the material balance equation, leaving
\begin{equation}
 p_{r,\rm m}'+\frac{2}{r}(p_{r,\rm m}-\pt^{\rm m})= J^t\mathcal E=\frac{q q'}{4\pi r^4}.
 \label{eq:force}
\end{equation}
With $p_{r,\rm m}=-\rho_{\rm m}$ and $\pt^{\rm m}=\pt^{(0)}+p_{\rm int}$, the left-hand side reduces to $-2p_{\rm int}/r$, which gives Eq.~\eqref{eq:interaction}. 
The Maxwell tensor has the opposite divergence, so the total stress-energy tensor is conserved.

The interaction stress vanishes as $r^2$ at the center and decays exponentially at large radii. 
The angular equation fixes the \emph{total} transverse pressure.
Assigning $p_{\rm int}$ to the electromagnetic sector~\cite{Alkac2026} therefore gives the same total stress-energy tensor. 
Both descriptions preserve the metric and electric field and hence the motion of minimally coupled particles. 
A dynamical model would also specify how the material stresses respond to perturbations.

Figure~\ref{fig:source} shows why the correction matters near $r=2w$. 
At this radius $\pt^{(0)}=0$, so the original prescription gives $\pt=u>0$. 
For $(\mu,\Qb)=(2,0.5)$, we find $w^2\mathcal R_{\rm old}=-0.00554679$.
The interaction stress is negative and exceeds $u$ in magnitude, giving $\pt=u+p_{\rm int}<0$.

For $\rho\geq0$ and $p_r=-\rho$, the strong energy condition reduces to $\pt\geq 0$. 
The zero of the total transverse pressure shifts from $r/w=1.99298$ to $2.00663$ when we include the interaction stress.
For this example, the corrected zero lies inside the inner horizon ($r_-/w=2.59458$) and below even the smallest periapsis ($\rp/w=2.06084$) among the three Gaussian orbits at $\Qb=0.5$ in Table~\ref{tab:core}. 
The ordering of the pressure zero and the inner horizon depends on the source parameters~\cite{Alkac2026}.

\section{Periapsis precession and orbit matching}
\label{sec:orbits}
\subsection{Motion over one radial cycle}

A test particle of rest mass $m_{\rm p}>0$ and charge $q_{\rm p}$ has specific charge 
$\epsp=q_{\rm p}/m_{\rm p}$.
We treat the metric and electric field as prescribed and neglect radiation reaction. 
In terms of proper time $\tau$, the action per unit rest mass is
\[
 -\int\dd\tau+\epsp\int A_\alpha\,\dd x^\alpha .
\]
Varying the particle's path gives the Lorentz force law
\[
 u^\nu\nabla_\nu u^\alpha=\epsp F^\alpha{}_\nu u^\nu,\qquad u^\alpha=\frac{\dd x^\alpha}{\dd\tau}.
\]
For $\epsp=0$ this reduces to the timelike geodesic equation.

By spherical symmetry, we may take the orbit to lie in the equatorial plane. 
In the gauge $\Phi(\infty)=0$, the conserved specific energy and angular momentum are
\[
 E=f\,\frac{\dd t}{\dd\tau}+\epsp\Phi,\qquad L=r^2\frac{\dd\phi}{\dd\tau}.
\]
We use $x=r/w$ and $\hat\tau=\tau/w$. 
We orient the azimuthal coordinate so that $\ell=L/w>0$. 
Using the normalization $u^\alpha u_\alpha=-1$, we obtain
\begin{equation}
 \begin{aligned}
 \left(\frac{\dd x}{\dd\hat\tau}\right)^2 &= R(x),\qquad \frac{\dd\phi}{\dd\hat\tau}=\frac{\ell}{x^2},\\
 R(x)&=(E-\epsp\Phi)^2-f\left(1+\frac{\ell^2}{x^2}\right).
 \end{aligned}
 \label{eq:radial}
\end{equation}
In the original exterior region we select the future-directed branch, for which $E-\epsp\Phi=f\,\dd t/\dd\tau>0$.

Let $\xp=\rp/w$ and $\xa=\ra/w$ be consecutive simple zeros of $R$, with $R>0$ for $\xp<x<\xa$. 
One radial cycle takes the particle from periapsis to apoapsis and back to periapsis. 
The outward and inward legs contribute equally to the accumulated azimuth. 
Subtracting one full revolution gives the signed periapsis shift
\begin{equation}
 \Aps\equiv\Delta\varpi = 2\int_{\xp}^{\xa} \frac{\ell\,\dd x}{x^2\sqrt{R(x)}}-2\pi .
 \label{eq:angle}
\end{equation}
When the particle sweeps out less than $2\pi$ in one cycle, the periapsis shifts backward even though $\phi$ increases. 
This gives retrograde precession ($\Aps<0$). 
We count every revolution, so $\Aps$ can exceed $2\pi$. 
For a bound exterior orbit, the ratio of the mean azimuthal frequency $\Omega_\phi$ to the radial frequency $\Omega_r$ gives the number of revolutions per radial cycle. 
Defining both frequencies with respect to the same time parameter, we obtain
\[
 \Aps=2\pi\left(\frac{\Omega_\phi}{\Omega_r}-1\right).
\]

\begin{figure}[tp]
\centering
\includegraphics[width=.98\textwidth]{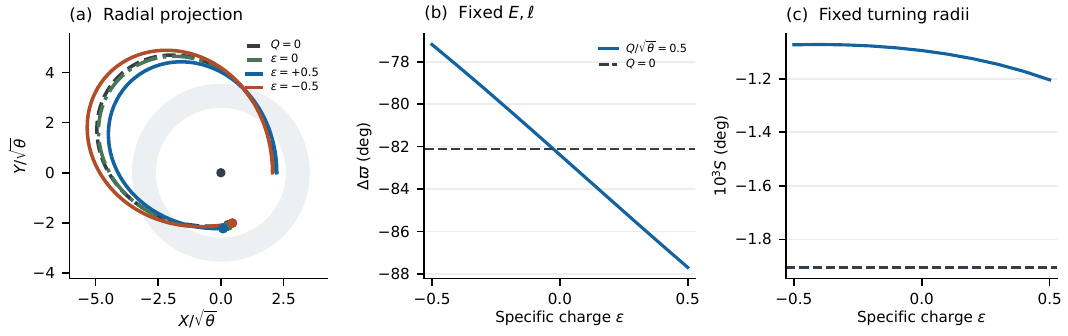}
\caption{Periapsis precession for two choices of orbit matching at $\mu=2$.
(a) One radial cycle for each Gaussian orbit in Table~\ref{tab:core}, projected onto the plane $(X,Y)=(r\cos\phi,r\sin\phi)$.
Each orbit starts at periapsis on the positive $X$ axis.
The dots on the curves mark the next periapsis.
The shaded annulus lies between the two horizons for $\Qb=0.5$.
(b) Gaussian shift $\Aps_{\Gm}$ at fixed $E$ and $\ell$.
(c) Gaussian--RN difference $S$ at fixed exterior turning radii $(\rp/M,\ra/M)=(4.5,24)$. 
The vertical axis shows $10^3 S$.
In (b) and (c), the solid curves correspond to $\Qb=0.5$.
The dashed lines show the respective uncharged values $\Aps_{\Gm}(0,0)$ and $10^3 S(0,0)$.}
\label{fig:bench}
\end{figure}

\begin{table}[tp]
\caption{Horizon-crossing orbits at $\mu=2$, $\ell=3.5$, and $E=+\sqrt{0.4}$. 
The first row uses the parameters of the bound orbit in Fig.~3 of Ref.~\cite{Xi2024}. 
The radii $\xp$ and $\xa$ refer to the Gaussian orbits. 
All shifts and differences are in degrees per radial cycle. 
The Schwarzschild trajectory ends at the singularity, so the two entries that require a complete Schwarzschild cycle are marked with dashes.}
\label{tab:core}
\centering\fontsize{9}{11}\selectfont\setlength{\tabcolsep}{2.5pt}
\begin{tabular*}{\textwidth}{@{\extracolsep{\fill}}ccrrrrrrr@{}}
\toprule
$\Qb$&$\epsp$&$\xp$&$\xa$&$\Aps_{\Gm}$&$\Aps_{\Rm}$&$T_{\Gm}$&$S$&$D_\Phi$\\
\midrule
0&0&2.101646&5.610263&$-82.1086$&---&0&---&0\\
0.5&0&2.145967&5.526145&$-82.3825$&$-2.2707$&$-0.2739$&$-80.1118$&0\\
0.5&$+0.5$&2.230823&5.124936&$-87.6918$&$-7.8656$&$-5.5832$&$-79.8262$&$+1.2666$\\
0.5&$-0.5$&2.060838&5.982650&$-77.1875$&$+1.6579$&$+4.9211$&$-78.8454$&$-1.9378$\\
\bottomrule
\end{tabular*}
\end{table}

\subsection{Three comparisons of the precession}

Let $\Aps_{\Gm}$ and $\Aps_{\Rm}$ denote the shifts in the Gaussian and RN backgrounds of Eq.~\eqref{eq:metric}.
We hold the ADM mass $M$ fixed and use the same rule to match the orbits in each comparison.

To measure the \emph{total charge effect}, we compare a Gaussian black hole of charge $Q$ with an uncharged one of the same width $w$,
\begin{equation}
 T_{\Gm}(\Qb,\epsp)= \Aps_{\Gm}(\Qb,\epsp)-\Aps_{\Gm}(0,0).
 \label{eq:total}
\end{equation}
At $Q=0$ the electric field vanishes, so all specific charges give the same reference shift.

The \emph{full finite-width correction} compares the Gaussian and RN predictions at the same $M$, $Q$,
and $\epsp$,
\begin{equation}
 S(\Qb,\epsp)=\Aps_{\Gm}(\Qb,\epsp)-\Aps_{\Rm}(\Qb,\epsp).
 \label{eq:matched}
\end{equation}
Both source profiles affect the metric. 
For a charged particle, $S$ also includes the change in the electric force. 
At $Q=0$, RN reduces to Schwarzschild and $S(0,0)$ measures the effect of the Gaussian mass profile alone.

For the RN family we likewise define
\[
 T_{\Rm}(\Qb,\epsp)=\Aps_{\Rm}(\Qb,\epsp)-\Aps_{\Rm}(0,0).
\]
Whenever all four matched cycles exist, we have
\begin{equation}
 T_{\Gm}-T_{\Rm}=S(\Qb,\epsp)-S(0,0).
 \label{eq:difference}
\end{equation}
The subtraction removes the contribution of the uncharged mass profile. 
In Fig.~\ref{fig:bench}(b), the value of the solid curve minus that of the dashed line gives $T_{\Gm}$ at fixed $E$ and $\ell$. 
In Fig.~\ref{fig:bench}(c), the same subtraction gives $10^3(T_{\Gm}-T_{\Rm})$ at fixed turning radii.

To isolate the \emph{direct electric contribution}, we keep the Gaussian metric $f_{\Gm}$ and use the Coulomb potential $\Phi_{\Rm}$ in Eq.~\eqref{eq:radial}. 
Let $\Aps_{\Cm}$ denote the resulting shift under the same matching rule. We can then write
\begin{equation}
 \begin{aligned}
 D_\Phi&=\Aps_{\Gm}-\Aps_{\Cm},\\
 S&=(\Aps_{\Cm}-\Aps_{\Rm})+D_\Phi .
 \end{aligned}
 \label{eq:potentialcontrol}
\end{equation}
In this decomposition, $\Aps_{\Cm}-\Aps_{\Rm}$ measures the effect of changing the metric at fixed Coulomb potential. 
The term $D_\Phi$ measures the effect of replacing the Coulomb potential with the Gaussian potential at fixed metric. 
It vanishes for a neutral particle.

The pair $(f_{\Gm},\Phi_{\Rm})$ serves as a diagnostic of the particle equation. 
In the physical Gaussian solution, the same source determines the metric and electric field.
The interaction stress in Eq.~\eqref{eq:interaction} affects a minimally coupled particle only through these two fields.

The response to a change in the charge width involves both fields. 
In Sec.~\ref{sec:width} we vary this width at fixed $M$, $Q$, and mass width and recompute the metric and electric field together.

\subsection{Two ways to match orbits}

Particles with the same $E$ and $\ell$ can reach very different radii in two spacetimes. 
For example, the orbit with $\Qb=0.5$ and $\epsp=+0.5$ in Table~\ref{tab:core} turns at $\xp=2.2308$ in the Gaussian geometry. 
At the same $E$ and $\ell$, the corresponding RN orbit reaches $\xp\simeq 0.0635$. 
To compare such orbits, we specify at the outset whether we hold the integrals of motion or the turning radii fixed.

\textit{Fixed energy and angular momentum.}
For the horizon-crossing orbits in Fig.~\ref{fig:bench}(a) and (b), we use the same $E$ and $\ell$ in the common gauge $\Phi(\infty)=0$. 
We solve $R(x_i)=0$ for the two turning radii. 
At a simple root, differentiating this equation with respect to $\epsp$ at fixed $E,\ell,\mu,\Qb$ gives
\begin{equation}
 \frac{\partial x_i}{\partial\epsp}= \frac{2[E-\epsp\Phi(x_i)]\,\Phi(x_i)}{R'(x_i)},\qquad i={\rm p,a}.
 \label{eq:response}
\end{equation}
Primes on $R$ denote $x$ derivatives at fixed $E,\ell$ and $\epsp$. 
Since $R>0$ between the simple roots, $R'(\xp)>0$ and \mbox{$R'(\xa)<0$}. 
For $Q>0$ and $E-\epsp\Phi(x_i)>0$ at both roots, the numerator in Eq.~\eqref{eq:response} is positive. Increasing $\epsp$ therefore moves the periapsis outward and the apoapsis inward. 
The three Gaussian orbits with $\Qb=0.5$ in Table~\ref{tab:core} illustrate this trend.

\textit{Fixed exterior turning radii.}
We now choose the same $\rp/M$ and $\ra/M$ in all models. 
Both radii lie outside each model's outer horizon. 
At each turning point, $R(x_i)=0$. Solving for $E$ on the future-directed branch gives
\begin{equation}
 E=\epsp\Phi(x_i)+\sqrt{f(x_i)(1+\ell^2/x_i^2)}, \qquad i={\rm p,a}.
 \label{eq:fixedaps}
\end{equation}
We solve these equations separately for $E$ and $\ell$ in each model, including the auxiliary calculation. 
We check that $R'(\xp)>0$, $R'(\xa)<0$, and $R(x)>0$ for $\xp<x<\xa$. 
These conditions ensure that the particle travels between the prescribed radii without encountering an intermediate turning point. 
In Fig.~\ref{fig:bench}(c), all orbits therefore sample the same interval, $4.5M\le r\le 24M$.

\section{Horizon-crossing orbits}
\label{sec:core}
\subsection{The uncharged reference orbit}

For all orbits in Table~\ref{tab:core}, we adopt the values $E=\sqrt{0.4}$ and $\ell=3.5$ of the bound orbit in Fig.~3 of Ref.~\cite{Xi2024}. 
For the uncharged Gaussian black hole at $\mu=2$, the horizons lie at $x_-=2.481430$ and $x_+=3.683644$.
The first orbit satisfies $\xp<x_-<x_+<\xa$, so the particle crosses both horizons on each leg of its radial motion. 
It sweeps out $277.8914^\circ$ between successive periapses, giving
\[
 \Aps_{\Gm}=277.8914^\circ-360^\circ=-82.1086^\circ .
\]
The backward shift in Fig.~\ref{fig:bench}(a) agrees with the direction of precession reported in Ref.~\cite{Xi2024}.

At a horizon $x_h$, Eq.~\eqref{eq:radial} gives $R(x_h)=[E-\epsp\Phi(x_h)]^2$. 
The orbits in Table~\ref{tab:core} cross both horizons with nonzero radial speed, so the integrand in Eq.~\eqref{eq:angle} remains finite. 
The full cycle spans successive regions of the analytically extended spacetime, as in the RN orbits discussed in Ref.~\cite{Grunau2011}. 
We assume that the background remains stationary across the inner horizon. 
An observer who stays in the original exterior can receive only those signals that the infalling particle emits before crossing the future event horizon.

We also vary $\ell$ and $\mu$ separately at fixed $E$ in the uncharged model. 
At $\mu=2$, the retrograde precession weakens as $\ell$ increases. 
Successive steps of $0.1$ from $\ell=3.5$ to $3.9$ reduce $|\Aps_{\Gm}|$ by progressively smaller amounts of $3.343^\circ$, $3.155^\circ$, $2.970^\circ$, and $2.789^\circ$.
At $\ell=3.5$, increasing $\mu$ from $2.0$ to $2.4$ changes $\Aps_{\Gm}$ from $-82.1086^\circ$ to $-75.3427^\circ$.

\subsection{Electric forces in the source region}

At $\mu=2$ and $\Qb=0.5$ ($Q/M=0.25$), the Gaussian horizons lie at $x_-=2.594583$ and $x_+=3.549051$.
Between them $f_{\Gm}<0$, so the current $J=J^t\partial_t$ in Eq.~\eqref{eq:maxwell} is spacelike,
$g(J,J)=-f_{\Gm}(J^t)^2>0$. 
We interpret $J$ here as the net current of the effective source. 
A single stream of massive charged particles would have a timelike current.

Charging the black hole changes the neutral particle's shift by $T_{\Gm}=-0.2739^\circ$ per cycle. 
We then hold $\Qb=0.5$ fixed and vary the particle charge [Fig.~\ref{fig:bench}(b)]. 
Relative to the neutral particle in this geometry, the shift changes by $-5.3093^\circ$ for $\epsp=+0.5$ and $+5.1950^\circ$ for $\epsp=-0.5$. 
The retrograde precession thus becomes stronger for the positive particle and weaker for the negative one.

As $\epsp$ increases, the periapsis moves outward and the apoapsis inward, as predicted by Eq.~\eqref{eq:response}.
At each periapsis, Gauss's law relates the local field to the fraction of charge enclosed within $\rp$,
\[
 \frac{\mathcal E(\rp)}{Q/\rp^2} =\frac{q(\rp)}{Q}=H(\xp).
\]
The enclosed fractions are $52.3\%$ for $\epsp=+0.5$ and $45.3\%$ for $\epsp=-0.5$. 
Each particle therefore encounters about half the Coulomb field at its periapsis.

To isolate the effect of the charge profile on the electric force, we keep the particle charge and the
Gaussian metric fixed. Replacing the Coulomb potential with the Gaussian potential gives $D_\Phi=+1.2666^\circ$ for $\epsp=+0.5$ and $D_\Phi=-1.9378^\circ$ for $\epsp=-0.5$. 
Since we keep $E$ and $\ell$ fixed, these values include the change in turning radii caused by the potential.

\subsection{Comparison with Reissner--Nordstr\"om}

At $\Qb=0.5$, the full Gaussian--RN difference $S$ is about $-80^\circ$ for all three particles. 
For the neutral particle, $D_\Phi=0$ and $S=-80.1118^\circ$. 
In this case the entire difference comes from the metric and the resulting change in the orbit.

For the same $E$ and $\ell$, the Gaussian orbits turn at $\xp>2$, whereas all three RN orbits reach
$\xp\simeq 0.0635$, just inside the RN inner horizon.
For $\epsp=+0.5$, the factor $E-\epsp\Phi_{\Rm}$ changes sign between the RN horizons at
$x=\epsp\Qb/E\simeq 0.3953$. 
There $f_{\Rm}<0$, so $R=-f_{\Rm}(1+\ell^2/x^2)>0$ and the particle crosses this radius with nonzero radial speed. 

At $Q=0$, the Gaussian orbit returns to periapsis, while the Schwarzschild trajectory ends at the singularity. 
For these values of $E$ and $\ell$, the Gaussian return cycle defines $T_{\Gm}$. 
The missing Schwarzschild cycle leaves $T_{\Rm}$ undefined.

\section{Exterior orbits at matched radii}
\label{sec:exterior}

\begin{table}[tp]
\caption{Exterior orbits with $(\rp/M,\ra/M)=(4.5,24)$ and $\mu=2$. 
We determine $E$ and $\ell$ separately for each metric and potential. 
The first row gives the uncharged reference shifts for $T_{\Gm}$ and $T_{\Rm}$. 
All angles are in degrees per radial cycle. 
We compute all differences before rounding and scale the last three columns as indicated.}
\label{tab:ext}
\centering\fontsize{9}{11}\selectfont\setlength{\tabcolsep}{2.5pt}
\begin{tabular*}{\textwidth}{@{\extracolsep{\fill}}ccrrrrrrr@{}}
\toprule
$\Qb$&$\epsp$&$\Aps_{\Gm}$&$\Aps_{\Rm}$&$T_{\Gm}$&$T_{\Rm}$&$10^3 S$&$10^3[S-S(0,0)]$&$10^6D_\Phi$\\
\midrule
0&0&646.037687&646.039592&0&0&$-1.904690$&0&0\\
0.5&0&564.706495&564.707589&$-81.331193$&$-81.332003$&$-1.094453$&$+0.810237$&0\\
0.5&$+0.5$&567.883218&567.884422&$-78.154469$&$-78.155170$&$-1.204005$&$+0.700685$&$+2.196318$\\
0.5&$-0.5$&571.954077&571.955150&$-74.083611$&$-74.084442$&$-1.073093$&$+0.831597$&$-1.854543$\\
\bottomrule
\end{tabular*}
\end{table}

The horizon-crossing orbits in Sec.~\ref{sec:core} sample different radial intervals in the two geometries. 
We now fix $\rp=4.5M$ and $\ra=24M$ in both, so that $(\xp,\xa)=(9,48)$ at $\mu=2$. 
We solve Eq.~\eqref{eq:fixedaps} for each orbit in Table~\ref{tab:ext}.
For example, at $\Qb=0.5$ the neutral Gaussian orbit has $E=0.9688665754$ and $\ell=7.42338648$.

\subsection{The neutral particle}

Increasing $Q/M$ from $0$ to $0.25$ reduces the periapsis advance by $81.331193^\circ$ per cycle in the Gaussian geometry and by $81.332003^\circ$ in RN. 
Thus RN accounts for nearly the entire reduction. 
The slightly smaller reduction in the Gaussian geometry gives $T_{\Gm}-T_{\Rm}\simeq+0.000810^\circ$.

The sign of $S$ also depends on the difference at $Q=0$, where the Gaussian advance is already smaller than the Schwarzschild advance. 
At $\Qb=0.5$, Eq.~\eqref{eq:difference} gives
\[
 \begin{aligned}
 S(0.5,0)&=S(0,0)+(T_{\Gm}-T_{\Rm})\\
 &\simeq (-1.904690+0.810237)\times10^{-3}\,\mathrm{deg}\\
 & =-1.094453\times10^{-3}\,\mathrm{deg}.
 \end{aligned}
\]
Charging the black hole narrows the gap while preserving the ordering of the two advances. 
In Fig.~\ref{fig:bench}(c), the point at $\epsp=0$ therefore lies above the dashed line and below zero.

\subsection{Charged particles}

For $\epsp=+0.5$, charging the Gaussian black hole changes the advance by $T_{\Gm}=-78.154469^\circ$.
At $Q/M=0.25$, the full difference from RN is $S=-0.001204005^\circ$. 
Equation~\eqref{eq:potentialcontrol} separates the metric and electric contributions,
\[
 \begin{aligned}
 S-D_\Phi&\simeq -1.206201\times 10^{-3}\,\mathrm{deg},\\
 D_\Phi&\simeq +2.1963\times 10^{-6}\,\mathrm{deg}.
 \end{aligned}
\]
The metric determines the sign and nearly all of the magnitude of $S$. 
The direct electric contribution offsets about $0.18\%$ of the metric contribution.
For $\epsp=-0.5$, $D_\Phi$ changes sign to $-1.8545\times10^{-6}$ degrees per cycle.

The source profile helps explain why $|D_\Phi|$ is so small. 
Even at periapsis, the sphere of radius $4.5M$ encloses almost all the charge.
The fractional departures from the Coulomb potential and field are largest at $\xp=9$, where Eq.~\eqref{eq:tail} gives
\[
 \begin{aligned}
 1-\frac{\Phi_{\Gm}(\xp)}{\Phi_{\Rm}(\xp)}&\simeq 1.9662\times10^{-10},\\
 1-\frac{\mathcal E(\rp)}{Q/\rp^2}&\simeq 8.35\times10^{-9}.
 \end{aligned}
\]
These ratios describe the local potential and field.
The accumulated angle also depends on the time spent near periapsis. 
As two radial roots approach each other, the factor $1/\sqrt{R}$ in Eq.~\eqref{eq:angle} gives increasing weight to this part of the orbit. 
In Sec.~\ref{sec:sep} we examine how this effect amplifies small differences between the models.

\section{Amplification near the exterior separatrix}
\label{sec:sep}
The separatrix divides bound exterior orbits from plunging trajectories. 
Just above this threshold, a particle can make many revolutions near periapsis before returning to apoapsis. 
Even when two orbits have the same turning radii, their precession can differ greatly if one lies closer to its separatrix. 

We follow the positively charged particle of Sec.~\ref{sec:exterior}, with $\epsp=+0.5$, $\mu=2$, and
$\Qb=0.5$. 
We keep $\ra/M=24$ fixed and decrease $s=\rp/M$. At each $s$, we determine $E$ and $\ell$ separately in each model using Eq.~\eqref{eq:fixedaps}. 
We denote the critical value of $s$ in a given model by $s_*$ and the gap above it by $d_*=s-s_*>0$.

\subsection{Origin of the logarithmic growth}

At $s=s_*$, the periapsis $\xp=\mu s$ coincides with the radius $\xs=\mu s_*$ of an unstable circular orbit.
The radial function has a double root there,
\[
 R(\xs)=R'(\xs)=0,\qquad R''(\xs)>0.
\]
A particle on the separatrix approaches this circular orbit asymptotically. 
To determine how the precession grows as $d_*$ decreases, we first calculate how rapidly the slope $R'(\xp)$ tends to zero.

Write $j=\ell^2$ and regard $E$ and $j$ as functions of $s$. 
A prime on $R$ denotes an $x$ derivative at fixed $E$ and $j$. 
Let $\mathsf J$ be the Jacobian of the two constraints $R(\xp)=R(\xa)=0$ with respect to $(E,j)$.
The row associated with each turning point $x_i$ is
\[
 \left(2[E-\epsp\Phi(x_i)],\,-\frac{f(x_i)}{x_i^2}\right).
\]
Since $\dd\xp/\dd s=\mu$ and $\xa$ is fixed, differentiating the two conditions along the family of orbits gives
\[
 \mathsf J
 \begin{pmatrix}\dd E/\dd s\\ \dd j/\dd s\end{pmatrix}
 =-\begin{pmatrix}\mu R'(\xp)\\0\end{pmatrix}.
\]
The right-hand side vanishes at $s=s_*$. 
The Jacobian is nonsingular at all three critical orbits in Table~\ref{tab:critical}, so 
$\dd E/\dd s=\dd j/\dd s=0$ there. 
The first-order change in $R'(\xp)$ therefore comes entirely from the change in $\xp$.
With $a_*=R''(\xs)/2>0$, we obtain
\begin{equation}
 \left.\frac{\dd}{\dd s}R'(\xp)\right|_{s_*}= \mu R''(\xs)=2\mu a_* .
 \label{eq:slope}
\end{equation}

Set $y=x-\xp$. Since $R(\xp)=0$ for every orbit, a Taylor expansion about the periapsis gives
\[
 \frac{R(\xp+y)}{y}= a_*(y+2\mu d_*)+O\bigl((y+d_*)^2\bigr).
\]
The leading term $R\simeq a_*y(y+2\mu d_*)$ explains the logarithm. 
For $y\ll 2\mu d_*$ the angular integrand in Eq.~\eqref{eq:angle} is proportional to $1/\sqrt{y}$, as at any simple turning point. 
In the range $2\mu d_*\ll y\ll 1$, it is proportional to $1/y$.
The lower end of this range moves toward zero as the periapsis approaches the separatrix.

For a fixed small $y_0>0$, the leading radial integral is
\[
 \begin{aligned}
 \int_0^{y_0} \frac{\dd y}{\sqrt{y(y+2\mu d_*)}}&=2\operatorname{arsinh}\sqrt{\frac{y_0}{2\mu d_*}}\\
 &=\ln(1/d_*)+O(1).
 \end{aligned}
\]
The relative error in the local integrand is $O(y+d_*)$.
Its contribution to the angle stays bounded because
\[
 \frac{y+d_*}{\sqrt{y(y+2\mu d_*)}}= O\!\left(1+\sqrt{\frac{d_*}{y}}\right).
\]
The remaining integral is also bounded since the apoapsis stays a simple root. 
Restoring the prefactor in Eq.~\eqref{eq:angle} and counting both legs of the radial cycle gives
\begin{equation}
 \Aps=K_*\ln(1/d_*)+O(1),\qquad K_*=\frac{2\ell_*}{\xs^2\sqrt{a_*}} .
 \label{eq:log}
\end{equation}
Here $\ell_*=\ell(s_*)$ and $K_*$ is in radians.
For all three models in Table~\ref{tab:critical}, reducing $d_*$ by a factor of ten adds 
$K_*\ln 10\simeq 432^\circ$ to the leading term. 
The relevant gap is measured from each model's own critical radius.

\begin{table}[tbp]
\caption{Critical periapsis and logarithmic coefficient at $\ra/M=24$, $\epsp=+0.5$, $Q/M=0.25$, and $w/M=0.5$.
The last column gives $K_*$ in degrees. 
The Coulomb control pairs the Gaussian metric with the Coulomb potential [Eq.~\eqref{eq:potentialcontrol}].}
\label{tab:critical}
\centering\small
\setlength{\tabcolsep}{2.2pt}
\begin{tabular*}{.82\linewidth}{@{\extracolsep{\fill}}lrr@{}}
\toprule
Model & $s_*=\rp^{\rm crit}/M$ & $180K_*/\pi$\\
\midrule
Classical RN & 4.29164390205809 & 187.41971\\
Gaussian (G) & 4.29163197265290 & 187.42811\\
Coulomb control (C) & 4.29163194947847 & 187.42813\\
\bottomrule
\end{tabular*}
\end{table}

\subsection{One periapsis and three critical radii}

The logarithmic coefficients in Table~\ref{tab:critical} differ by less than $0.01^\circ$ per unit of $\ln(1/d_*)$.
The Gaussian critical radius lies $1.19294\times10^{-5}M$ below the RN value. 
At fixed Gaussian metric, replacing the Coulomb potential with the Gaussian potential raises the critical radius by $2.31744\times10^{-8}M$.

\begin{figure}[tbp]
\centering
\includegraphics[width=.63\linewidth]{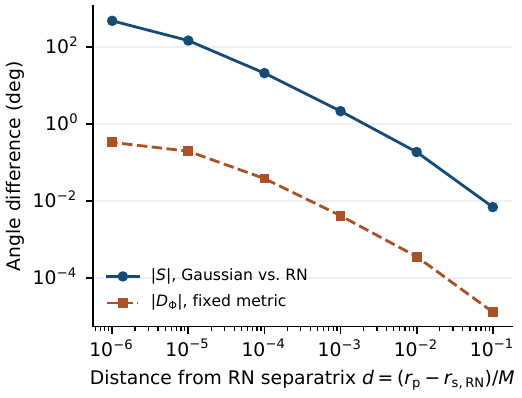}
\caption{Precession differences per radial cycle at six matched exterior periapses. 
The horizontal axis gives $d=(\rp-r_{{\rm s},\Rm})/M$ with $r_{{\rm s},\Rm}=Ms_{*,\Rm}$.
Circles show the full Gaussian--RN difference $|S|$.
Squares show the direct electric contribution $|D_\Phi|$ at fixed Gaussian metric. 
Throughout the scan $S<0$ and $D_\Phi>0$. Lines join the calculated points.
The parameters are those of Table~\ref{tab:critical}.}
\label{fig:scan}
\end{figure}

We label each set of matched orbits in Fig.~\ref{fig:scan} by its gap from the RN separatrix, $d=s-s_{*,\Rm}$.
At the same $s$, the other two gaps are
\[
 \begin{aligned}
 d_{\Gm}&=s-s_{*,\Gm}\simeq d+1.19294\times10^{-5},\\
 d_{\Cm}&=s-s_{*,\Cm}\simeq d_{\Gm}+2.31744\times10^{-8}.
 \end{aligned}
\]
Thus $d<d_{\Gm}<d_{\Cm}$. 
At $d=10^{-4}$, for example, $d_{\Gm}$ exceeds $d$ by $11.93\%$, while $d_{\Cm}$ exceeds $d_{\Gm}$ by only $0.0207\%$. 
The RN orbit therefore lies closest to its separatrix. 
The other two orbits lie almost equally far from theirs.

\subsection{Testing the logarithmic estimate}

As $d$ decreases from $10^{-2}$ to $10^{-4}$, the full difference $S$ changes from $-0.18825^\circ$ to
$-21.04872^\circ$ per radial cycle. 
Over the same interval, $D_\Phi$ grows from $+0.000364^\circ$ to $+0.038656^\circ$.
At $d=10^{-4}$, the Gaussian and Coulomb potentials at periapsis still differ by only $1.284\times10^{-9}$ of the Coulomb value.

To estimate how much of this amplification comes from the shifts in the critical radii, we retain only the
logarithmic terms in Eq.~\eqref{eq:log} and use the same coefficient $K_{\Rm}\equiv K_{*,\Rm}$ for all three orbits. 
At $d=10^{-4}$, the estimates in degrees per radial cycle are
\[
 \begin{aligned}
 S&\simeq K_{\Rm}\ln\!\left(\frac{d}{d_{\Gm}}\right)\simeq -21.12186^\circ,\\
 D_\Phi&\simeq K_{\Rm}\ln\!\left(\frac{d_{\Cm}}{d_{\Gm}}\right)\simeq +0.0388003^\circ .
 \end{aligned}
\]
The ordering $d<d_{\Gm}<d_{\Cm}$ makes the first logarithm negative and the second positive. 
Relative to the full integrals, the errors are $0.35\%$ for $S$ and $0.37\%$ for $D_\Phi$.
Thus the shifts in the critical radii account for most of the amplification at this periapsis.

\subsection{The limit at the RN separatrix}

At the smallest gap in Fig.~\ref{fig:scan}, $d=10^{-6}$, we find $S=-479.61024^\circ$ and $D_\Phi=+0.33546^\circ$.
Since Eq.~\eqref{eq:angle} counts every revolution, this value of $S$ means that the particle in RN completes about $1.33$ more revolutions per radial cycle than the particle in the Gaussian spacetime.

As $d\to0^+$, only the RN orbit approaches a double root.
Consequently $S=-K_{\Rm}\ln(1/d)+O(1)$ tends to $-\infty$. 
Both $d_{\Gm}$ and $d_{\Cm}$ remain positive, so both orbits in the Gaussian metric retain simple turning points at $s=s_{*,\Rm}$. 
Evaluating Eq.~\eqref{eq:angle} for these orbits gives
\[
 \lim_{d\to 0^+} D_\Phi= \left.(\Aps_{\Gm}-\Aps_{\Cm})\right|_{s=s_{*,\Rm}}\simeq +0.36357^\circ .
\]

The reference orbit for $T_{\Gm}$ lies in the uncharged Gaussian geometry. 
At $\ra/M=24$ its critical periapsis is $s_{*,\Gm}^{(0)}\simeq 4.3636299$, so a complete exterior cycle requires
\[
 d>s_{*,\Gm}^{(0)}-s_{*,\Rm}\simeq 0.0719860.
\]
All six points in Fig.~\ref{fig:scan} admit $S$ and $D_\Phi$. 
Only $d=10^{-1}$ also admits the uncharged cycle, giving $T_{\Gm}=-236.8429^\circ$ and $S=-0.007025^\circ$.

The comparison $D_\Phi$ replaces the potential at fixed metric. 
We next vary the width of the charge distribution and allow both the metric and the electric field to respond.

\section{Varying the charge width at fixed mass and charge}
\label{sec:width}

The Gaussian--RN difference $S$ includes the effects of both the mass and charge profiles. 
To isolate the response to charge broadening, we increase the charge width $w_q$ by $1\%$ at fixed ADM mass $M$, total charge $Q$, and width $w_{\rm m}$ of the material density.

\subsection{Two Gaussian widths}

In a phenomenological extension of Sec.~\ref{sec:source}, we set $w_{\rm m}=w$ and $w_q=\lambda w$, with
$\lambda$ close to unity. 
The original solution has $\lambda=1$. For a Gaussian current with $J_\lambda^t=Qg_{w_q}(r)$, the enclosed charge, potential, field energy, and material density are
\begin{equation}
 \begin{aligned}
 q_\lambda(r)&=QH(r/w_q),\qquad \Phi_\lambda(r)=\frac{Q}{r}h(r/w_q),\\
 U_\lambda&=\frac{Q^2}{2\sqrt{2\pi}\,w_q},\\
 \rho_{{\rm m},\lambda}(r)&=(M-U_\lambda)g_w(r).
 \end{aligned}
 \label{eq:two}
\end{equation}
Broadening the charge profile reduces the fraction $H(r/w_q)$ of charge inside any fixed radius $r>0$.
The electric field weakens and its total energy $U_\lambda$ decreases. 
At fixed $M$, the material contribution $M-U_\lambda$ increases by the same amount.
The material density thus increases at fixed width.

To obtain the mass function, set $b(r)=h(r/w_q)$ and let primes denote $r$ derivatives. 
Substituting $q_\lambda=Q(b-rb')$ into Eq.~\eqref{eq:budget} gives
\begin{equation}
 \frac{q_\lambda^2}{2r^2} =\frac{Q^2}{2}\left[(b')^2-
 \frac{\dd}{\dd r}\left(\frac{b^2}{r}\right)\right].
 \label{eq:primitive}
\end{equation}
Since $b'=e^{-r^2/(4w_q^2)}/(\sqrt{\pi}\,w_q)$, integrating the first term over all radii gives $U_\lambda$. 
The boundary term $b^2/r$ vanishes at the center and at infinity. 
At finite $r$, it supplies the last term in the enclosed mass,
\begin{equation}
 \begin{aligned}
 m_\lambda(r)={}&(M-U_\lambda)H(r/w)\\
 &+U_\lambda\erf\!\left(\frac{r}{\sqrt{2}\,w_q}\right)-\frac{Q^2}{2r}h(r/w_q)^2 .
 \end{aligned}
 \label{eq:wmass}
\end{equation}
Differentiation recovers
$m_\lambda'=4\pi r^2\rho_{{\rm m},\lambda} +q_\lambda^2/(2r^2)$. 
With $f_\lambda=1-2m_\lambda/r$ and $p_{{\rm int},\lambda}=-q_\lambda q_\lambda'/(8\pi r^3)$, the source satisfies the angular Einstein equation \eqref{eq:angular} and radial force balance \eqref{eq:force} at each width.

\subsection{Electric and metric contributions}

Let $\lambda_1=1$ and $\lambda_2=1.01$. 
We denote the periapsis shift calculated with $f_{\lambda_i}$ and $\Phi_{\lambda_j}$ by $\Aps_{ij}$. 
The shifts $\Aps_{11}$ and $\Aps_{22}$ correspond to the two physical sources.
We first change the potential at fixed metric and then the metric at fixed potential,
\begin{equation}
 \begin{aligned}
 \Delta_\Phi&=\Aps_{12}-\Aps_{11},\\
 \Delta_f&=\Aps_{22}-\Aps_{12},\\
 \Delta_w\Aps&=\Aps_{22}-\Aps_{11}= \Delta_\Phi+\Delta_f .
 \end{aligned}
 \label{eq:widthsplit}
\end{equation}
The auxiliary shift $\Aps_{12}$ pairs the original metric with the new potential. 
Thus $\Delta_\Phi$ compares two Gaussian potentials, while $D_\Phi$ in Eq.~\eqref{eq:potentialcontrol} compares the original Gaussian potential with the Coulomb potential. 
Both terms vanish for a neutral particle.

We repeat the orbit matching at each step. 
For horizon-crossing orbits we fix $E$ and $\ell$ and recompute the turning radii. 
For exterior orbits we fix the radii and solve for $E$ and $\ell$.

Changing the metric first gives the intermediate shift $\Aps_{21}$. 
For $\epsp=+0.5$ at $d=10^{-4}$, this lowers the electric term by $1.34\times10^{-7}$ degrees and raises the metric term by the same amount.
Their sum $\Delta_w\Aps$ is independent of the order.

\begin{table}[tp]
\caption{Change in periapsis precession as $w_q$ increases from $w$ to $1.01w$ at fixed $M$, $Q$, and $w_{\rm m}=w$, with $\mu=2$ and $\Qb=0.5$.
The first three rows fix $E=\sqrt{0.4}$ and $\ell=3.5$.
The remaining rows fix both turning radii, with $\ra/M=24$.
In the last six rows $d=\rp/M-s_{*,\Rm}$.
All angles are in degrees per radial cycle. 
The last three columns give the electric, metric, and net changes in Eq.~\eqref{eq:widthsplit}, computed before rounding.}
\label{tab:width}
\centering\fontsize{9}{11}\selectfont\setlength{\tabcolsep}{2.5pt}
\begin{tabular*}{.96\textwidth}{@{\extracolsep{\fill}}lcrrrr@{}}
\toprule
Orbit matching & $\epsp$ & $\Aps_{11}$ & $\Delta_\Phi$ & $\Delta_f$ & $\Delta_w\Aps$\\
\midrule
Fixed $E,\ell$ & $0$ & $-82.382512$ & $0$ & $+0.0169544$ & $+0.0169544$\\
 & $+0.5$ & $-87.691810$ & $+0.0217034$ & $+0.0178144$ & $+0.0395178$\\
 & $-0.5$ & $-77.187472$ & $-0.0305970$ & $+0.0160630$ & $-0.0145340$\\
\midrule
$\rp/M=4.5$ & $0$ & $564.706495$ & $0$ & $-9.01743\times10^{-8}$ & $-9.01743\times10^{-8}$\\
 & $+0.5$ & $567.883218$ & $+1.06310\times10^{-6}$ & $-9.93748\times10^{-8}$ & $+9.63728\times10^{-7}$\\
 & $-0.5$ & $571.954077$ & $-8.97636\times10^{-7}$ & $-8.82568\times10^{-8}$ & $-9.85893\times10^{-7}$\\
\midrule
$d=10^{-1}$ & $+0.5$ & $700.634165$ & $+5.99947\times10^{-6}$ & $-5.61909\times10^{-7}$ & $+5.43756\times10^{-6}$\\
$d=10^{-2}$ & $+0.5$ & $1128.018550$ & $+1.55518\times10^{-4}$ & $-1.45640\times10^{-5}$ & $+1.40954\times10^{-4}$\\
$d=10^{-3}$ & $+0.5$ & $1557.194619$ & $+0.00177274$ & $-1.65984\times10^{-4}$ & $+0.00160676$\\
$d=10^{-4}$ & $+0.5$ & $1969.824383$ & $+0.0163614$ & $-0.00153193$ & $+0.0148294$\\
$d=10^{-5}$ & $+0.5$ & $2275.335763$ & $+0.0837517$ & $-0.00784301$ & $+0.0759087$\\
$d=10^{-6}$ & $+0.5$ & $2374.358187$ & $+0.1421167$ & $-0.0133105$ & $+0.1288061$\\
\bottomrule
\end{tabular*}
\end{table}

\subsection{Which orbits are sensitive to charge broadening?}

The horizon-crossing orbits in Table~\ref{tab:width} have negative periapsis shifts. 
A positive change therefore weakens their retrograde precession. 
For the neutral particle, the metric alone gives $\Delta_w\Aps=+0.01695^\circ$. 
At $\epsp=+0.5$, the two terms reinforce each other, giving $+0.03952^\circ$. 
At $\epsp=-0.5$, the negative electric term outweighs the positive metric term. 
The net change of $-0.01453^\circ$ strengthens the retrograde precession.

For exterior orbits with $(\rp/M,\ra/M)=(4.5,24)$, $|\Delta_w\Aps|$ is below $10^{-6}$ degrees per cycle for all three particles. 
For $\epsp=+0.5$, moving the periapsis to $d=10^{-4}$ at fixed apoapsis increases the response from $+9.64\times10^{-7}$ degrees to $+0.01483^\circ$.

At $d=10^{-4}$, the metric accounts for most of the Gaussian--RN difference $S=-21.05^\circ$
(Sec.~\ref{sec:sep}). 
The response to a $1\%$ increase in $w_q$ comes mainly from the electric field.
Here $\Delta_\Phi=+0.01636^\circ$ and $\Delta_f=-0.00153^\circ$, so the metric offsets about $9.4\%$ of the electric contribution.

\subsection{Amplification near the separatrix}

For $\epsp=+0.5$ and $\ra/M=24$, broadening the charge profile moves the critical periapsis outward by $M\delta s_*\simeq8.887\times10^{-9}M$. 
At fixed $s=\rp/M$, the gap from the Gaussian separatrix shrinks from 
$d_{\Gm}=s-s_{*,\Gm}$ to $d_{\Gm}-\delta s_*$. 
The particle therefore sweeps out a larger angle near the unstable circular orbit.

Keeping the initial coefficient $K_{*,\Gm}$ in the logarithmic term of Eq.~\eqref{eq:log}
gives
\begin{equation}
 \Delta_w\Aps\simeq K_{*,\Gm} \ln\!\left(\frac{d_{\Gm}}{d_{\Gm}-\delta s_*}\right).
 \label{eq:widthlog}
\end{equation}
At $d=10^{-4}$, the estimate gives $+0.01488^\circ$ and direct integration gives $+0.01483^\circ$.
At $d=10^{-6}$, the corresponding values are $+0.12887^\circ$ and $+0.12881^\circ$.

Expanding the logarithm for $\delta s_*\ll d_{\Gm}$ gives 
$\Delta_w\Aps\simeq K_{*,\Gm}\delta s_*/d_{\Gm}$.
The relevant gap is $d_{\Gm}\simeq d+1.19294\times10^{-5}$ (Table~\ref{tab:critical}). 
Between these two orbits, the RN gap $d$ decreases by a factor of $100$ and the Gaussian gap $d_{\Gm}$ by a factor of $8.66$.
Direct integration gives an $8.69$-fold increase in $\Delta_w\Aps$.

As $d\to 0^+$, both Gaussian gaps remain positive. 
Evaluating Eq.~\eqref{eq:angle} at $s=s_{*,\Rm}$ for the two widths gives $\Delta_w\Aps\to+0.13961^\circ$.

To leading order, an outward shift of the critical radius by $M\delta s_*$ mimics an inward shift of the periapsis by the same amount. 
An independent estimate of $\rp$ therefore helps constrain $w_q$ from the precession.

\section{Dynamical near-degeneracy at fixed mass and charge}
\label{sec:degeneracy}
\subsection{What information reaches an exterior orbit?}

Once $M$ and $Q$ are fixed, how much of the radial source profile can be recovered from one periapsis advance? 
There are two reasons why the answer can be very little. Only the tails of the mass and charge distributions affect the difference of the exterior fields.
Matching the turning points then removes part of the change in the radial potential. 
We quantify both effects below.

The Israel--Carter--Robinson black hole uniqueness results provide a useful point of comparison~\cite{Israel1967,Israel1968,Carter1971,Robinson1975,Chrusciel2012}.
In four dimensions, under the standard hypotheses of stationarity, asymptotic flatness, analyticity, global regularity of the exterior and a connected nondegenerate horizon, a vacuum black hole has the Kerr exterior. 
Its mass and angular momentum fix that geometry. 
For a static black hole with a purely electric electrovacuum exterior, the corresponding solution is RN, fixed by $M$ and $Q$.
In spherical symmetry the latter conclusion also follows directly on any source-free interval extending to infinity. 
There $q=Q$, $m(r)=M-Q^2/(2r)$ and $\Phi=Q/r$ by Eqs.~\eqref{eq:maxwell} and \eqref{eq:budget}.
A minimally coupled particle confined to that region has exactly the RN advance at the same turning radii and specific charge.

In the Gaussian model the material density and charge current extend outside the horizon. 
To see their effect, set $z=M/r$, $\eta=Q/M$, and let $D(z)=1-H(\mu/z)$ be the fraction of the charge outside $r$ in the common-width model. 
In this section functions of $z$ are evaluated at $x=\mu/z$. With $\delta f=f_{\Gm}-f_{\Rm}$ and $\delta\Phi=\Phi_{\Gm}-\Phi_{\Rm}$, integration inward from infinity gives
\begin{equation}
 \begin{aligned}
 \delta\Phi(z)&=-\eta\int_0^z D(v)\,\dd v,\\
 \delta f(z)&=2\frac{\Mb}{M}zD(z)- \eta^2 z\int_0^z [2D(v)-D(v)^2]\,\dd v .
 \end{aligned}
 \label{eq:exteriortails}
\end{equation}
The first equation follows from Gauss's law. 
The second follows by subtracting the RN energy outside $r$ from the Gaussian energy outside $r$ in Eq.~\eqref{eq:budget}. 
The first term in $\delta f$ comes from the material tail and the second from the change in electric field energy. 
The two metrics have the same $1/r$ and $1/r^2$ terms and the two potentials have the same Coulomb term.
Equation~\eqref{eq:tail} bounds the remaining terms by a Gaussian times powers of $r/w$. The nonzero exterior current and density place this model outside the electrovacuum hypotheses.
We use the term \emph{dynamical near-degeneracy} for the close agreement of the predicted advances over a specified family of orbits. 
The analogy with the no-hair property is thus restricted to a particular observable and a stated accuracy.

\subsection{A uniform bound for matched orbits}

Use the inverse turning radii $a=M/\ra$, $b=M/\rp$, with $0<a<b$, and write $\Delta=b-a$. For each model $i=\Gm,\Rm$, define $k_i=(M/L_i)^2$ and
\begin{equation}
 \begin{aligned}
 P_i(z)&=k_i[E_i-\epsp\Phi_i(z)]^2-(k_i+z^2)f_i(z),\\
 W_i(z)&=\frac{P_i(z)}{(z-a)(b-z)},\qquad z=a+\Delta\sin^2(\psi/2).
 \end{aligned}
 \label{eq:normalised}
\end{equation}
Here $P_i=(\dd z/\dd\phi)^2$. 
The positive-energy conditions in Eq.~\eqref{eq:fixedaps} fix $E_i$ and $k_i$ separately.
At simple turns $W_i$ extends continuously to the endpoints.
Equation~\eqref{eq:angle} becomes
\begin{equation}
 \Aps_i+2\pi=2\int_0^\pi W_i(z(\psi))^{-1/2}\,\dd\psi .
 \label{eq:angularW}
\end{equation}

We first quantify the change in $W$ due to the exterior tails when the orbital constants are refitted. 
Write $c=(1-\epsp^2)\eta^2$ and define the field contribution at the Gaussian values of the orbital constants,
\begin{equation}
 T(z)=k_{\Gm}\big\{[E_{\Gm}-\epsp\Phi_{\Gm}]^2- [E_{\Gm}-\epsp\eta z]^2\big\}- (k_{\Gm}+z^2)\delta f .
 \label{eq:fieldT}
\end{equation}
Let $I T$ be the straight line through $(a,T(a))$ and $(b,T(b))$.
The part of $P_{\Gm}-P_{\Rm}$ left after subtracting $T$ is a quadratic with leading coefficient 
$-c(k_{\Gm}-k_{\Rm})$.
The full difference vanishes at both turns. Hence
\begin{equation}
 W_{\Gm}-W_{\Rm}=c(k_{\Gm}-k_{\Rm})+\frac{T-I T}{(z-a)(b-z)} .
 \label{eq:secant}
\end{equation}
The last quotient is the difference of the secant slopes on $[a,z]$ and $[z,b]$, divided by $\Delta$. 
The interpolation remainder also bounds it by $\|T''\|_\infty/2$. 
With derivatives taken in $z$, we obtain
\begin{equation}
 \|W_{\Gm}-W_{\Rm}\|_\infty\le B\equiv |c|\,|k_{\Gm}-k_{\Rm}|
 + \min\left\{\frac{\sup T'-\inf T'}{\Delta}, \frac{\|T''\|_\infty}{2}\right\}.
 \label{eq:fieldB}
\end{equation}
The second estimate stays useful even for nearly circular orbits.
We now turn this bound on the radial motion into one on the precession. 
The first part of the result applies to any two matched radial factors satisfying the stated inequalities.

\begin{samepage}
\begin{proposition}[Dynamical near-degeneracy]
\label{prop:near}
Consider minimally coupled timelike probes with the same specific charge and the same exterior turning radii at fixed $M$ and $Q$.
Suppose the RN radial factor satisfies $W_{\Rm}(z)\ge m_0+\gamma(b-z)$ on $[a,b]$, with $m_0>0$ and $\gamma\geq 0$. 
If $\|W_{\Gm}-W_{\Rm}\|_\infty\leq B<m_0$, then, in radians per radial cycle,
\begin{equation}
 |S|\leq \frac{\pi B}{(m_0-B)\sqrt{m_0-B+\gamma\Delta}} .
 \label{eq:stability}
\end{equation}
In particular, for the common-width Gaussian solution with $Q/M=1/4$ and $w/M=1/2$, the entire family
\begin{equation}
 |\epsp|\leq \tfrac12,\qquad \rp\geq 4.5M,\qquad \ra\geq 24M,\qquad \rp<\ra<\infty
 \label{eq:domain}
\end{equation}
admits the matched exterior cycles and satisfies
\begin{equation}
 |S|<0.0073^\circ\quad\text{per radial cycle}.
 \label{eq:uniform}
\end{equation}
On a separate sequence at fixed apoapsis, suppose the RN periapsis approaches a nondegenerate double root as in Sec.~\ref{sec:sep}, and the matched Gaussian orbit continues smoothly to a regular cycle with two simple turning points. 
Then, in radians,
\begin{equation}
 S=-K_{*,\Rm}\ln(1/d)+O(1),\qquad d=\rp/M-s_{*,\Rm}\longrightarrow 0^+ .
 \label{eq:singularS}
\end{equation}
\end{proposition}
\end{samepage}

\begin{proof}
Put $h_0=m_0-B$. Both factors in Eq.~\eqref{eq:angularW} are bounded below by $h_0+\gamma(b-z)$. 
Applying the mean value theorem to $u^{-1/2}$ gives
\begin{align*}
 |S|&\leq B\int_0^\pi \frac{\dd\psi}{[h_0+\gamma\Delta\cos^2(\psi/2)]^{3/2}}\\
 &\leq \frac{B}{\sqrt{h_0}}\int_0^\pi \frac{\dd\psi}{h_0+\gamma\Delta\cos^2(\psi/2)}
 =\frac{\pi B}{h_0\sqrt{h_0+\gamma\Delta}} .
\end{align*}
The last integral follows by setting $t=\tan(\psi/2)$.

For the RN orbit, polynomial division gives
\begin{equation}
 W_{\Rm}(z)=1+c k_{\Rm}-2(a+b+z) + \eta^2\big[a^2+ab+b^2+(a+b)z+z^2\big].
 \label{eq:WRN}
\end{equation}
For the domain in Eq.~\eqref{eq:domain}, $-W'_{\Rm}>1.95$.
Dropping the nonnegative $c k_{\Rm}$ gives a lower bound at $b$, $1-2a-4b+\eta^2(a^2+2ab+3b^2)$. 
This decreases in both endpoints and exceeds $0.0383$ even at $a=1/24$, $b=2/9$.
Appendix~\ref{app:bounds} establishes the turning solutions and bounds the terms in Eq.~\eqref{eq:fieldB} uniformly.
For $b\geq 1/6$ we have $\Delta\geq 1/8$ and $B\leq 8.1\times10^{-7}$. 
Using $h_0>0.038$ in Eq.~\eqref{eq:stability} and converting to degrees gives
\[
 |S|\frac{180}{\pi}< \frac{180(8.1\times10^{-7})}{0.038\sqrt{0.038+1.95/8}}< 0.0073 .
\]
For $b\leq 1/6$, $W_{\Rm}(b)\geq 1/4$ and $B<1.01\times10^{-8}$, giving $|S|<1.5\times 10^{-5}$ degrees even with $\gamma=0$. 
In each case $W_{\Gm}>0$, including at the endpoints. 
This proves that both turns are simple and that the entire intervening interval is allowed.

Finally, on the sequence in Eq.~\eqref{eq:singularS}, the continuous Gaussian factor $W_{\Gm}(z(\psi))$ at the limiting orbit has a strictly positive minimum on $[0,\pi]$. 
By continuity it stays bounded away from zero for sufficiently small $d$. 
Its angular integral thus has a finite limit. 
Subtracting the RN expansion in Eq.~\eqref{eq:log} proves Eq.~\eqref{eq:singularS}.
\end{proof}

\subsection{Why the bound changes near the separatrix}

Equation~\eqref{eq:secant} identifies the cancellation caused by matching. 
The refitted orbital constants absorb the straight-line part of $T$, leaving its departure from that line and a term proportional to the change in $k$. 
For a small change $\delta W$ at fixed turns on a branch with $W\geq m>0$,
\begin{equation}
 \delta\Aps=-\int_0^\pi\frac{\delta W}{W^{3/2}}\,\dd\psi
 + O\!\left(\frac{\|\delta W\|_\infty^2}{m^{5/2}}\right).
 \label{eq:kernel}
\end{equation}
The weight is positive. 
A perturbation of one sign can contribute coherently over the full radial interval. 
Small tails, endpoint matching and a positive lower bound for $W$ together explain the weak response. 
At $(\rp/M,\ra/M)=(4.5,24)$ the actual $|S|$ ranges from $0.001073^\circ$ to $0.001204^\circ$ for the three specific charges in Table~\ref{tab:ext}.

At a simple periapsis $W_i(b)=-P_i'(b)/\Delta$. 
This quantity tends to zero as the two radial roots merge. 
The particle then spends a large fraction of its azimuthal motion close to the unstable circular orbit. Its local radial curvature $R''(\xs)$ sets the coefficient $K_*$ in Eq.~\eqref{eq:log}. 
The shift of the double root changes the argument of the logarithm. 
In the scan of Sec.~\ref{sec:sep}, reducing $d$ from $10^{-2}$ to $10^{-4}$ increases $|S|$ by a factor of about 112, while the fractional deviations of the potential and electric field from Coulomb grow by only $9.1\%$ and $8.6\%$, respectively.

\begin{figure}[!hb]
\centering
\includegraphics[width=.94\linewidth]{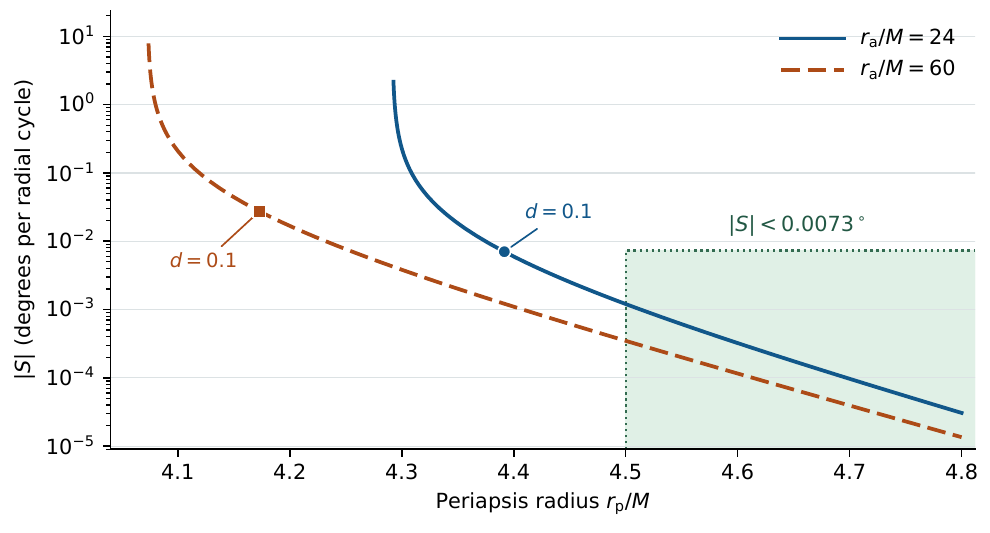}
\caption{Exterior residual at $Q/M=0.25$, $w/M=0.5$ and $\epsp=+0.5$ for two apoapses. 
Each point compares Gaussian and RN orbits at the same turning radii. 
The two marked orbits have the same RN gap $d=0.1$ but different periapses. 
The shaded region indicates the bound of Proposition~\ref{prop:near} for the displayed interval $\rp/M\geq 4.5$. 
The vertical scale is logarithmic.}
\label{fig:bound}
\end{figure}

Figure~\ref{fig:bound} separates the effects of radial location and criticality. 
At $d=0.1$, increasing $\ra/M$ from 24 to 60 moves $\rp/M$ from $4.391644$ to $4.172891$ and changes $S$ from $-0.007025^\circ$ to $-0.027428^\circ$. 
Both periapses lie outside the event horizon and below the lower radius in Eq.~\eqref{eq:domain}. 
A cut on $d$ alone would treat the two orbits alike. 
The uniform estimate uses the radial location as well. 
The two curves use 172 matched pairs. 
Changing the Gauss--Legendre order from 56 to 80 on each of two panels in a stretched inverse radius changes each advance by less than $4\times10^{-24}$ degrees.

Table~\ref{tab:critical} gives $s_{*,\Cm}<s_{*,\Gm}<s_{*,\Rm}$.
The $1\%$ broadening shifts the Gaussian critical radius outward by $8.89\times10^{-9}M$, less than its $1.19\times10^{-5}M$ separation from the RN value. 
Thus as $d\to0^+$ the original and broadened Gaussian orbits and the Coulomb control all retain positive gaps. 
Equation~\eqref{eq:singularS} applies to $S$, while $D_\Phi$ and $\Delta_w\Aps$ both approach finite limits. 
This example shows why a large $|S|$ can coexist with a much smaller response to charge broadening.

\subsection{A width change and a change in the fitted periapsis}

At fixed apoapsis let $\delta s$ be a change in the fitted periapsis $s=\rp/M$ and $\delta s_*$ the shift of the Gaussian critical periapsis caused by changing $w_q$. 
Keeping $K_{*,\Gm}$ fixed as in Eq.~\eqref{eq:widthlog}, the change in the leading logarithmic term is
\begin{equation}
 \delta\Aps_{\log}=K_{*,\Gm} \ln\!\left(\frac{d_{\Gm}}{d_{\Gm}+\delta s-\delta s_*}\right)
 \simeq K_{*,\Gm}\frac{\delta s_*-\delta s}{d_{\Gm}}, \quad |\delta s-\delta s_*|\ll d_{\Gm}.
 \label{eq:phasegap}
\end{equation}
The phase itself grows logarithmically, while its leading sensitivity to a displacement scales as $1/d_{\Gm}$. 
Equal displacements preserve the gap. 
Consequently, a width change at fixed periapsis can be mimicked to leading order by changing the periapsis by $-\delta s_*$ at fixed width. 
This distinction matters for a measurement over many cycles.

\section{When can an exterior orbit resolve the charge width?}
\label{sec:observables}
\subsection{From precession to orbital frequencies}

The horizon-crossing orbits of Sec.~\ref{sec:core} probe the field inside the charge distribution. 
On exterior orbits, a distant observer can in principle track successive periapsis passages. 
The frequency ratio $\mathcal K=\Omega_\phi/\Omega_r$ counts the azimuthal revolutions, including fractional turns, per radial cycle. 

Let $T_r$ be the time between successive periapses in the coordinate $t$ normalized at infinity.
Since $\Omega_r=2\pi/T_r$ and $\Omega_\phi=(2\pi+\Aps)/T_r$, Eqs.~\eqref{eq:radial} and \eqref{eq:angle} give
\begin{equation}
 \begin{aligned}
 \frac{T_r}{M} &=\frac{2}{\mu}\int_{\xp}^{\xa} \frac{E-\epsp\Phi(x)}{f(x)\sqrt{R(x)}}\,\dd x,\\
 \mathcal K&=1+\frac{\Aps}{2\pi},\qquad \Delta_w\mathcal K=\frac{\Delta_w\Aps}{2\pi}.
 \end{aligned}
 \label{eq:frequencies}
\end{equation}
The angles here are in radians. 
A common redshift of the two frequencies cancels in $\mathcal K$.
For a neutral particle, $\Delta_w\mathcal K$ measures the change in the geometry. 
For a charged particle, it also includes the change in the Lorentz force.

Table~\ref{tab:frequencies} compares the two widths $w_q=w$ and $1.01w$ at fixed $M$, $Q$, and $w$.
For each $Q/M$ and $\epsp$, we set $\ra/M=24$ and choose $\rp/M$ to lie $d=10^{-4}$ above the corresponding RN separatrix. 
We then use the same two turning radii for both Gaussian orbits. 
For example, at $Q/M=0.40$ and $w/M=0.50$, the neutral orbit lies $d_{\Gm}=1.274\times10^{-4}$ above the initial Gaussian separatrix.

\begin{table*}[t]
\caption{Exterior response to a \(1\%\) increase in charge width at \(\ra/M=24\) and
\(d=10^{-4}\). Each row uses its own RN critical radius for the indicated \(Q/M\) and
\(\epsp\). Both turning radii are held fixed across the two Gaussian widths.
The extremal charge, outer horizon and frequencies refer to the initial Gaussian
source. Frequencies are in mHz for \(M_z=10^6M_\odot\).
The final columns give the signed changes in the precession in degrees per radial cycle and in the
frequency ratio, \(\Delta_w\mathcal K=\Delta_w\Aps[{\rm deg}]/360\).}
\label{tab:frequencies}
\centering\small
\begin{tabular*}{\textwidth}{@{\extracolsep{\fill}}rrrrrrrrrr@{}}
\toprule
\(w/M\)& \(Q/M\)& \(Q_{\rm ext}/M\)& \(r_+/M\)& \(\epsp\)& \(\xp\)&
\(\nu_r\)& \(2\nu_\phi\)& \(\Delta_w\Aps\) (deg)& \(\Delta_w\mathcal K\)\\
\midrule
0.50 & 0.25 & 0.408773 & 1.77453 & $0$ & 8.5772 & 0.2690 & 3.4817 & $-1.462\times10^{-3}$ & $-4.060\times10^{-6}$\\
0.50 & 0.25 & 0.408773 & 1.77453 & $+0.5$ & 8.5835 & 0.2554 & 3.3057 & $+1.483\times10^{-2}$ & $+4.119\times10^{-5}$\\
\addlinespace[2pt]
0.50 & 0.40 & 0.408773 & 1.59017 & $0$ & 8.3362 & 0.2750 & 3.5196 & $-7.901\times10^{-3}$ & $-2.195\times10^{-5}$\\
0.50 & 0.40 & 0.408773 & 1.59017 & $+0.5$ & 8.3439 & 0.2521 & 3.2233 & $+5.034\times10^{-2}$ & $+1.398\times10^{-4}$\\
\addlinespace[2pt]
0.32 & 0.95 & 0.951871 & 1.18046 & $0$ & 9.4078 & 0.3145 & 4.3364 & $-1.389\times10^{-3}$ & $-3.859\times10^{-6}$\\
0.32 & 0.95 & 0.951871 & 1.18046 & $+0.5$ & 8.8092 & 0.2513 & 3.4068 & $+1.113\times10^{-2}$ & $+3.091\times10^{-5}$\\
\addlinespace[2pt]
0.25 & 0.99 & 0.995102 & 1.11789 & $0$ & 11.3377 & 0.3192 & 4.5233 & $-1.868\times10^{-7}$ & $-5.188\times10^{-10}$\\
0.25 & 0.99 & 0.995102 & 1.11789 & $+0.5$ & 10.2634 & 0.2529 & 3.5615 & $+4.539\times10^{-7}$ & $+1.261\times10^{-9}$\\
\bottomrule
\end{tabular*}
\end{table*}

\subsection{Charge, width, and the horizon condition}

Two conditions determine which black holes we compare.
First, the material contribution $M-U_\lambda$ must be nonnegative. 
Equation~\eqref{eq:two} therefore requires
\begin{equation}
 \frac{w_q}{M}\geq\frac{(Q/M)^2}{2\sqrt{2\pi}}.
 \label{eq:massbound}
\end{equation}
For $Q/M=0.99$, the minimum width is about $0.1955M$. 
Second, each orbit must lie outside the event horizon at both widths. 
We find the extremal charge $Q_{\rm ext}$ by solving $f_\lambda(r_{\rm e})=f_\lambda'(r_{\rm e})=0$ and verify that $\rp>r_+$ in each case.

At $\lambda=1$ and $w/M=0.50$, the extremal charge is $Q_{\rm ext}/M=0.408773$. 
Thus $Q/M=0.40$ is already close to extremality for this width.
At $w/M=0.25$, the limit rises to $0.995102$, allowing a comparison at $Q/M=0.99$, close to the RN extremal value of unity.

At $w/M=0.50$, raising $Q/M$ from $0.25$ to $0.40$ increases $|\Delta_w\mathcal K|$ for the neutral particle by a factor of $5.4$, giving the largest neutral response in Table~\ref{tab:frequencies}.
For $Q/M=0.99$ and $w/M=0.25$, the precession changes by only $-1.87\times10^{-7}$ degrees per cycle.
Both $Q/M$ and $w/M$ change in this comparison.
As $\rp/M$ decreases from $4.17$ to $2.83$, the periapsis moves farther out in units of the initial charge width, from $\xp=8.34$ to $11.34$.

The Gaussian tails explain why this distinction matters. 
At fixed $M$, $Q$, $w$, and $r$, we differentiate the potential in Eq.~\eqref{eq:two} and write the enclosed mass as $M$ minus the energy outside $r$. This gives
\begin{equation}
 \begin{aligned}
 \partial_\lambda\Phi_\lambda(r) &=-\frac{Q}{\sqrt{\pi}\lambda^2 w}\, e^{-x^2/(4\lambda^2)},\\
 \partial_\lambda m_\lambda(r) &=-\frac{U_\lambda}{\lambda}[1-H(x)]\\
 &\quad-\int_r^\infty \frac{q_\lambda(u)\,\partial_\lambda q_\lambda(u)}{u^2}\,\dd u .
 \end{aligned}
 \label{eq:widthtail}
\end{equation}
Here $\partial_\lambda q_\lambda(u)=-QuH'(u/w_q)/(\lambda^2 w)$, where $H'$ denotes the derivative with respect to its argument. 
Both derivatives in Eq.~\eqref{eq:widthtail} decay exponentially at large $r/w$. 
The ratio $\rp/w$ thus sets the scale of the local changes in the fields.
The gap to the separatrix controls how strongly these changes affect the accumulated phase.

\subsection{How many radial cycles give one degree?}
\label{sec:cycles}

Two distinct questions arise in a phase measurement. 
One is whether two black hole models give distinguishable orbits. 
The other is whether a change in the charge width within the Gaussian family can be resolved. 
We use $\delta\Aps=S$ for the first comparison and $\delta\Aps=\Delta_w\Aps$ for the second. 
We start both trajectories at periapsis with the same azimuth. 
At the end of $N$ radial cycles in each model the difference in unwrapped azimuth is
\begin{equation}
 \delta\phi_N=\sum_{j=1}^N\delta\Aps_j,\qquad \delta\phi_N=N\delta\Aps,\qquad
 N_{1^\circ}=\left\lceil\frac{1^\circ}{|\delta\Aps|}\right\rceil .
 \label{eq:coherence}
\end{equation}
The sum allows cycle-to-cycle changes. 
The last two expressions apply to repeated identical cycles, with $\delta\Aps$ in degrees in the last expression. 
We use one degree as a reference phase scale. 
The detector sensitivity enters separately in Eq.~\eqref{eq:test}.

\begin{table}[tbp]
\centering
\caption{Radial cycles needed to accumulate an absolute difference of one degree at fixed orbital parameters. 
All rows have $\ra=24M$ and $w=0.5M$. The first two compare the initial Gaussian model with RN.
The remaining rows compare charge widths $w$ and $1.01w$ at fixed $M,Q$ and mass width. 
Each $d$ is measured from the RN separatrix for that row. Counts use unrounded shifts.}
\label{tab:cycles}
\small
\setlength{\tabcolsep}{3pt}
\begin{tabular*}{.98\linewidth}{@{\extracolsep{\fill}}lrrlrr@{}}
\toprule
Difference & $Q/M$ & $\epsp$ & Periapsis & $\delta\Aps$ (deg/cycle) & $N_{1^\circ}$\\
\midrule
$S$ & 0.25 & 0 & $\rp=4.5M$ & $-1.09445\times10^{-3}$ & 914\\
$S$ & 0.25 & $+0.5$ & $\rp=4.5M$ & $-1.20400\times10^{-3}$ & 831\\
\midrule
$\Delta_w\Aps$ & 0.25 & $+0.5$ & $\rp=4.5M$ & $+9.63728\times10^{-7}$ & $1\,037\,638$\\
 & 0.25 & $+0.5$ & $d=10^{-2}$ & $+1.40954\times10^{-4}$ & $7\,095$\\
 & 0.25 & $+0.5$ & $d=10^{-3}$ & $+1.60676\times10^{-3}$ & 623\\
 & 0.25 & $+0.5$ & $d=10^{-4}$ & $+1.48294\times10^{-2}$ & 68\\
 & 0.25 & $+0.5$ & $d=10^{-5}$ & $+7.59087\times10^{-2}$ & 14\\
 & 0.25 & $+0.5$ & $d=10^{-6}$ & $+1.28806\times10^{-1}$ & 8\\
 & 0.40 & 0 & $d=10^{-4}$ & $-7.90118\times10^{-3}$ & 127\\
\bottomrule
\end{tabular*}
\end{table}

At $(\rp/M,\ra/M)=(4.5,24)$, the neutral Gaussian and RN orbits accumulate a degree of separation in 914 radial cycles (Table~\ref{tab:cycles}). 
Even for the positive probe, resolving a $1\%$ width change on this interval would take more than a million identical cycles at the same phase scale. 
Moving the periapsis to $d=10^{-4}$ increases this width response by a factor of $1.54\times10^4$. 
The accumulated excess then reaches $1.0084^\circ$ in 68 cycles. 
At $d=10^{-6}$ it reaches $1.0304^\circ$ in eight cycles.

In an inspiral the available time matters as much as this increase per cycle. 
To use the constant-gap approximation over $N$ cycles, a sufficient slow-drift condition for each Gaussian orbit is
\begin{equation}
 N T_r\,\sup|\dot d_{\Gm}|\ll d_{\Gm},
 \label{eq:coherentgap}
\end{equation}
provided the other orbital parameters and the logarithmic coefficient also change little. 
Here the gap refers to the corresponding instantaneous separatrix, including its dependence on the apoapsis, and the period and derivative use the same clock. 
When the gap changes appreciably, the sum in Eq.~\eqref{eq:coherence} must account for the evolving shifts and any changes in their sign.

\subsection{An eccentric inspiral in the LISA band}

In an eccentric extreme mass-ratio inspiral (EMRI), a compact body passes through periapsis many times.
An EMRI may produce $10^4$--$10^5$ gravitational-wave cycles in the detector band~\cite{Babak2017}. Such long signals allow coherent phase measurements. 
The number of radial periods spent at a particular gap depends on the inspiral dynamics.
During slow orbital evolution, the gravitational-wave spectrum contains harmonics at frequencies
$m\nu_\phi+n\nu_r$, where $m$ and $n$ are integers~\cite{Drasco2006}. 
At fixed $m$, harmonics with consecutive values of $n$ are separated by $\nu_r$.

For a primary of redshifted mass $M_z=(1+z_{\rm cos})M$ at cosmological redshift $z_{\rm cos}$, the two fundamental frequencies in the observer's frame are
\[
 \nu_r=\left(\frac{T_r}{M}\frac{GM_z}{c^3}\right)^{-1}, \qquad \nu_\phi=\mathcal K\nu_r .
\]
We take $M_z=10^6M_\odot$ and a secondary-to-primary mass ratio of $10^{-5}$. 
The mass ratio affects the orbital evolution and the signal strength. 
It drops out of the conservative frequencies at leading order.

For the neutral secondary at $Q/M=0.40$ and $w/M=0.50$, $\nu_r=0.275$~mHz and $2\nu_\phi=3.52$~mHz.
The latter lies in the millihertz band of the Laser Interferometer Space Antenna (LISA)~\cite{LISA2024}.
A $1\%$ increase in $w_q$ changes $\mathcal K$ by $-2.195\times10^{-5}$. 
If all other parameters were known, resolving this change at the $1\sigma$ level would require an absolute uncertainty $\sigma_{\mathcal K}\lesssim 2.2\times10^{-5}$.

The shift in $2\nu_\phi$ also depends on the radial period. 
With subscripts $1$ and $2$ denoting the initial and broadened profiles, we obtain
\[
 \Delta_w(2\nu_\phi)=2\nu_{r,1}\Delta_w\mathcal K+ 2\mathcal K_2\Delta_w\nu_r .
\]
The first term gives $-12.071$~nHz. 
The radial period shortens, so the second term adds $+5.706$~nHz.
The net shift at fixed radii is $-6.365$~nHz. 
For the same black hole, the hypothetical charged secondary with $\epsp=+0.5$ has a different periapsis at the same $d$ and gives a shift of $+37.94$~nHz.

The cycle count in Table~\ref{tab:cycles} compares the two signals at their respective periapses. 
The detector compares waveforms at the same time. 
For a harmonic with indices $(m,n)$, the intrinsic phase difference accumulated over a common observer time $T$ is
\begin{equation}
 \delta\Psi_{mn}(T)=2\pi\int_0^T \big[m\,\delta\nu_\phi(t_{\rm obs})
+n\,\delta\nu_r(t_{\rm obs})\big]\,\dd t_{\rm obs}.
 \label{eq:detectorphase}
\end{equation}
In the neutral $Q/M=0.40$ example, 127 initial radial periods span $5.35$ observer days. 
With frequencies held fixed, $|\delta\Psi_{20}|$ reaches one degree after $1/(360|\Delta_w(2\nu_\phi)|)=5.05$ days, before refitting.
For comparison, the 127-cycle estimate requires $T_r|\dot d_{\Gm}|\ll1.00\times10^{-6}$ per cycle from Eq.~\eqref{eq:coherentgap}. 
These estimates specify the residence time and slow drift that a radiation-reaction calculation would need to test.

\subsection{How much of the signal survives a change of periapsis?}

Equation~\eqref{eq:phasegap} suggests an explicit test. 
For the same neutral secondary, the $1\%$ broadening gives $\delta s_*=-5.38\times10^{-9}$. 
Varying only the periapsis of the initial model, we solve $\mathcal K_1(s+\delta s)=\mathcal K_2(s)$ at fixed apoapsis.
The solution $\delta s=+5.36\times10^{-9}$ agrees with $-\delta s_*$ to within $0.4\%$. 
At the same $M_z$, the unrounded fit gives
\begin{equation}
 2\nu_{\phi,2}(s)-2\nu_{\phi,1}(s+\delta s)\simeq +1.49~{\rm pHz}.
 \label{eq:ratiofit}
\end{equation}
The absolute frequency residual is more than 4000 times smaller than the $6.365$~nHz shift at fixed radii. 
The corresponding phase over the same 5.05 days is only about $0.00023^\circ$.
A single frequency ratio at one epoch therefore constrains mainly the orbital gap. 
Independent information on the periapsis at the scale of $5\times10^{-9}M$ would help in this example. 
Another possibility is to track harmonics over a range of radii and test whether one evolving orbit can reproduce their frequencies and frequency derivatives simultaneously.

\subsection{Requirements for a waveform measurement}

These examples assume a sustained charge and a width comparable to $M$. 
Ambient plasma tends to neutralize a nonrotating charged black hole~\cite{Gong2019}.
A microscopic $w_q/M$ would also restrict $|Q|/M$ to small values through Eq.~\eqref{eq:massbound}. 
For $w_q\simeq w$, the Gaussian tails would then be exponentially small at radii of several $M$.

The time spent near the separatrix depends on the rate of energy and angular momentum loss. 
If the losses of specific energy and angular momentum per cycle scale linearly with the mass ratio, reducing that ratio slows the drift at a given gap. 
It also weakens the signal at fixed distance. 
The transition to plunge further limits the number of cycles~\cite{OShaughnessy2003}.

Models of inspirals in RN and Kerr--Newman illustrate how gravitational and electromagnetic radiation affect the orbit~\cite{Zhu2018,Zi2023}. 
Predicting a waveform for the Gaussian source would require both fluxes, the response of the matter to perturbations, self-force corrections, and a model of the transition to plunge.

A waveform analysis would fit the signal from the broader profile with templates for the original width.
For one detector channel, define 
$\delta\tilde h=\tilde h_{1.01}(\nu,\boldsymbol\xi_0) -\tilde h_1(\nu,\boldsymbol\xi)$, where each strain includes the detector response. 
A local criterion for distinguishability is~\cite{Lindblom2008}
\begin{equation}
 \min_{\boldsymbol\xi}\,4\int_0^\infty \frac{|\delta\tilde h|^2}{S_n(\nu)}\,\dd\nu \gtrsim 1 .
 \label{eq:test}
\end{equation}
Here $S_n$ is the one-sided strain noise spectral density and $\boldsymbol\xi_0$ specifies the injected signal. 
The fit varies the masses, total charge, orbital elements, the secondary's specific charge, and the initial phases.
Table~\ref{tab:frequencies} gives the frequency shifts before fitting.

A simple estimate relates the one-degree example to this criterion.
Consider a single harmonic of constant amplitude in locally flat noise, observed for many oscillations. 
Let $\rho_{\rm sn}$ be its signal-to-noise ratio. 
If its phase difference grows linearly from zero to $\Theta$ radians, fitting a constant phase removes the mean $\Theta/2$. 
The remaining mean square is $\int_0^1 \Theta^2(u-1/2)^2\,\dd u=\Theta^2/12$.
For small $\Theta$ the norm of the remaining strain difference is then approximately 
$\rho_{\rm sn}|\Theta|/\sqrt{12}$.
A one-degree ramp gives a norm of unity at $\rho_{\rm sn}\simeq 198$ in this restricted fit. 
Fitting an independent constant frequency would absorb the entire linear ramp. 
In an evolving source the information has to come from constraints on the orbit or from the part of the frequency evolution shared across harmonics that a change of the other parameters cannot reproduce.
The relevant target for an EMRI is therefore a coherent phase residual that survives the fit in Eq.~\eqref{eq:test}.

\section{Conclusions}
\label{sec:conclusions}

How closely can an extended, charged source reproduce the periapsis advance of a black hole with an electrovacuum exterior? 
For the common Gaussian width $w=0.5M$ and charge $Q=0.25M$, Proposition~\ref{prop:near} bounds the difference from RN by $0.0073^\circ$ per radial cycle for all the matched orbits in Eq.~\eqref{eq:domain}. 
This is a dynamical analogue of the no-hair property for one observable. 
The accuracy of the approximation depends on the exterior matter and charge tails, the choice of matching and the distance from a double radial root. 
The presence of matter outside the horizon is essential to the distinction from electrovacuum uniqueness.

The total charge, the finite extent of both sources and the charge width leave different signatures. 
For a neutral particle with turning radii $4.5M$ and $24M$, increasing $Q/M$ from zero to $0.25$ reduces the Gaussian advance by $81.3312^\circ$ per cycle. 
The RN prediction at the final charge differs from the Gaussian value by just $0.001094^\circ$. 
Varying the charge width alone at fixed mass, total charge and mass width produces a still smaller shift on this interval.

An orbit can become more sensitive in two ways. 
The horizon-crossing example samples the source directly in the ideal spacetime extension. 
An exterior orbit approaching the separatrix accumulates azimuth close to the unstable circular orbit. 
A small change of the charge width then displaces the double root. 
At $d=10^{-4}$ and $\epsp=+0.5$, the direct electric force accounts for most of the $+0.01483^\circ$ response to a $1\%$ broadening. 
The metric accounts for most of the $-21.05^\circ$ Gaussian--RN difference at those same turning radii. 
Along the sequence approaching the RN separatrix, the latter difference diverges logarithmically while the width response stays finite.

The positive probe would accumulate a degree of excess azimuth in 68 identical radial cycles at $d=10^{-4}$ or eight at $d=10^{-6}$.
For a neutral secondary with $Q/M=0.40$ and $w/M=0.50$, the corresponding count at $d=10^{-4}$ is 127. 
An eccentric inspiral could distinguish a sustained, extended charge distribution if it spends enough time in this region and the waveform constrains the orbital gap independently. 
Our fit to a single frequency ratio shows how closely a change in periapsis can reproduce the effect of broadening. 
Following several harmonics through the orbital evolution provides a way to test this degeneracy against detector noise.

\section*{Acknowledgements}
\noindent\textit{Use of AI tools.}
The authors derived the analytical results independently.
They used OpenAI's ChatGPT to help draft and edit the manuscript, develop the code, and check the field and orbital equations. 
Appendix~\ref{app:num} describes how the code was tested. 
The authors take responsibility for the content of this paper.

\section*{Data and software availability}
The Python code and numerical data that support the findings of this study are
openly available at: \url{https://github.com/wanghaoyu042-beep/charge-profile-precession}.  
After extracting the ZIP file, run \texttt{validate.py} with Python to check the reference data. 
To reproduce the 17 CSV tables and three figures, install the packages listed in \texttt{requirements.txt} and run \texttt{run\_all.py}.

\section*{Conflict of interest}
The authors declare no conflicts of interest.

\appendix
\renewcommand{\theHsection}{appendix.\Alph{section}}
\section{Independent derivations and numerical checks}
\label{app:num}

\subsection{Orbital frequencies from the radial action}

For a bound exterior orbit, the Hamilton--Jacobi radial
action provides an independent way to compute both orbital
frequencies. Its derivatives give the frequency ratio
$\mathcal K$ and the radial period $T_r$.

In the gauge $A=-\Phi\,\dd t$, the canonical radial momentum
per unit rest mass on the outgoing branch is
$P_r=\sqrt{R}/f$. The dimensionless radial action is
\begin{equation}
 \mathcal J_r(E,\ell)
 =\frac{1}{2\pi w}\oint P_r\,\dd r
 =\frac{1}{\pi}\int_{\xp}^{\xa}
       \frac{\sqrt{R(x)}}{f(x)}\,\dd x .
 \label{eq:action}
\end{equation}
We vary $E$ and $\ell$ independently, keeping the background
and the specific charge $\epsp$ fixed. The moving endpoints
contribute no boundary terms because $P_r$ vanishes at
both turning points. At fixed $x$,
\[
 \partial_\ell P_r=-\frac{\ell}{x^2\sqrt{R}},
 \qquad
 \partial_E P_r=\frac{E-\epsp\Phi}{f\sqrt{R}} .
\]
At simple turning points, both derivatives have integrable
inverse square-root singularities. Comparing their
integrals with Eqs.~\eqref{eq:angle} and
\eqref{eq:frequencies} gives
\[
 -\partial_\ell\mathcal J_r=\mathcal K,\qquad
 \frac{2\pi}{\mu}\partial_E\mathcal J_r=\frac{T_r}{M}.
\]

We tested both charge widths for each of the eight orbits
in Table~\ref{tab:frequencies}. Near the separatrix, rounding
the periapsis affects the accumulated angle. We therefore
used the same input radii for both methods, taking $\rp/M$
to 17 significant digits from the archived data and setting
$\ra/M=24$. We solved for $E$ and $\ell$ at each width.

We evaluated the action derivatives with a five-point
centered difference formula, using a step of $10^{-18}$
and 70 decimal digits of working precision. At every
displaced $E$ or $\ell$, we solved for both turning
points again. We integrated the action in $1/x$ with 64
nodes per panel and the reference integrals in $x$ with
56 nodes per panel. The first two entries in
Table~\ref{tab:verification} measure agreement between
the two methods at identical input radii.

\subsection{Einstein equations and force balance}

We computed the Einstein tensor directly from the metric
function $f(r)$. With primes denoting $r$ derivatives,
\[
 G^t{}_t=\frac{rf'+f-1}{r^2},\qquad
 G^\vartheta{}_\vartheta=\frac{f''}{2}+\frac{f'}{r}.
\]
We evaluated $f$ from Eq.~\eqref{eq:metric} for
$\lambda=1$ and from Eq.~\eqref{eq:wmass} for
$\lambda=1.01$.
Independently, we computed the density and pressures
from the Gaussian matter and charge distributions.
Before adding $p_{\rm int}$, the angular residual equals
$-qq'/r^3$ [Eq.~\eqref{eq:residual}]. The interaction
stress cancels this term analytically for all $r>0$.

We set $w=1$ and tested $\mu=2$ and $\Qb=0,\pm0.5$
at both widths. For each of the six
parameter sets we used $r/w=0.1,1,2,3,4,9,48$ and
both horizon radii. With the full source, the largest
absolute residual in the temporal and angular equations
was below $3\times10^{-47}$ in 48-digit arithmetic.
We also checked Gauss's law, the material force balance
in Eq.~\eqref{eq:force}, conservation of the total stress
tensor, and the field energy in Eq.~\eqref{eq:budget}.

\subsection{Orbit integration and convergence}

We evaluated the orbital integrals with 48 decimal
digits of working precision. For prescribed $E$ and $\ell$, we
bracketed the simple roots of $R$. For prescribed turning
radii, we solved Eq.~\eqref{eq:fixedaps}.
To remove the endpoint singularities, we set
\begin{equation}
 x(\chi)=\xp+(\xa-\xp)\sin^2(\chi/2),\quad
 0\leq\chi\leq\pi .
 \label{eq:chi}
\end{equation}
Writing $R=(x-\xp)(\xa-x)\widehat W(x)$ gives
\[
 \Aps+2\pi=2\ell\int_0^\pi
 \frac{\dd\chi}{x(\chi)^2\sqrt{\widehat W(x(\chi))}} .
\]
For simple turning points, $\widehat W$ has finite positive
limits at both ends. They are $R'(\xp)/(\xa-\xp)$ at
periapsis and $-R'(\xa)/(\xa-\xp)$ at apoapsis,
where $R'=\dd R/\dd x$ at fixed $E$ and $\ell$.

\begin{table}[t]
\caption{Largest absolute differences between numerical
evaluations, rounded to three significant digits. Angles
are in degrees per radial cycle. The period $T_r/M$ and
frequency ratio $\mathcal K$ are dimensionless.
The panel checks compare the 48-node result in $x$
with both the 24-node result in $x$ and the 48-node
result in $1/x$.}
\label{tab:verification}
\centering\small
\setlength{\tabcolsep}{2pt}
\begin{tabular*}{.87\linewidth}{@{\extracolsep{\fill}}llr@{}}
\toprule
Comparison & Quantity & Max. difference\\
\midrule
Radial action, Table~\ref{tab:frequencies} & $\mathcal K$ & $1.50\times10^{-35}$\\
 & $T_r/M$ & $4.96\times10^{-32}$\\
48 vs.\ 96 nodes, Table~\ref{tab:ext} & $\Aps$ & $6.86\times10^{-15}$\\
DOP853, Tables~\ref{tab:core} and \ref{tab:ext} & $\Aps_{\Gm}$ & $3.87\times10^{-10}$\\
Panel checks, Fig.~\ref{fig:scan} & $\Aps$ & $1.81\times10^{-12}$\\
Panel checks, Table~\ref{tab:width} & $\Aps_{ij}$ & $2.47\times10^{-20}$\\
Panel checks, Table~\ref{tab:frequencies} & $\Aps$ & $1.80\times10^{-20}$\\
 & $T_r/M$ & $2.42\times10^{-21}$\\
RN elliptic integral & $\Aps_{\Rm}$ & $2.12\times10^{-26}$\\
\bottomrule
\end{tabular*}
\end{table}

For Tables~\ref{tab:core} and \ref{tab:ext}, we used
96-point Gauss--Legendre quadrature. We checked all
eight Gaussian orbits by integrating
\[
 \frac{\dd^2x}{\dd\hat\tau^2}=\frac{R'(x)}{2},
 \qquad
 \frac{\dd\phi}{\dd\hat\tau}=\frac{\ell}{x^2}
\]
in double precision with DOP853.
Starting at periapsis, we located the next apoapsis
and periapsis by detecting zeros of the radial velocity.
For the charged RN background and the Coulomb control,
we also evaluated the angular integral in $1/x$.

Near the separatrix we formed $s=s_{*,\Rm}+d$ at
working precision. To resolve the rapid variation near
periapsis, we divided $[0,\pi]$ at $\chi=\pi/n$ for
$n=1024,256,64,16,4$. On each of the six panels we
used 48 Gauss--Legendre nodes. We repeated the
calculation with 24 nodes and with $1/x$ linear in
$\sin^2(\chi/2)$.

The checks cover all three models at the six gaps in
Fig.~\ref{fig:scan}, both orders of the decomposition
in Eq.~\eqref{eq:widthsplit}, and all 16 frequency
calculations in Table~\ref{tab:frequencies}.
For the latter we integrated both the azimuth and the
coordinate time. We used
$GM_\odot/c^3=4.925490947\,\mu{\rm s}$ to convert the
periods to observer-frame frequencies.

For the additional scan in Fig.~\ref{fig:bound} we used 60 decimal
digits and resolved the near-periapsis part of the integral by a
second change of variables. In each model set
$\Delta u=1/\xp-1/\xa$ and
\[
 \frac{1}{x}=\frac{1}{\xp}-\Delta u\sin^2\alpha,\qquad
 \alpha=\beta\sinh v,\qquad
 \beta^2=\frac{2\mu(s-s_*)}{\xp^2\Delta u}.
\]
We divided $0\le v\le\operatorname{arsinh}[\pi/(2\beta)]$
into two equal panels. The scale $\beta$ resolves the change from
a simple radial root to the nearly double root in Eq.~\eqref{eq:log}.
The 56- and 80-node rules give the agreement reported in
Sec.~\ref{sec:degeneracy}. This numerical test illustrates the
behaviour of the residual. The uniform estimate follows from
the inequalities in Appendix~\ref{app:bounds}.

The Python routines for the integrations, plots and consistency
tests were developed with assistance from OpenAI's ChatGPT.
The plotted points in Fig.~\ref{fig:bound} come from direct orbit
integrations. The cycle counts in Table~\ref{tab:cycles} use the
unrounded numerical shifts. For Eq.~\eqref{eq:ratiofit}, a second
calculation in inverse radius checks the fitted frequency residual
against the calculation in areal radius.

The supplementary script \texttt{check\_identity.py} solves
Eq.~\eqref{eq:certturn} by bisection for 20 matched pairs,
including $\ra=10^4M$ and a nearly circular pair with
$(\rp/M,\ra/M)=(23.999,24)$. It checks Eqs.~\eqref{eq:secant},
\eqref{eq:WRN} and \eqref{eq:refit}, and compares a 112-node
quadrature of Eq.~\eqref{eq:angularW} with the RN elliptic
integral below. The largest absolute difference between these
RN angles is below $10^{-60}$ radians for the stated tests.
This agreement measures numerical consistency at fixed inputs.

\subsection{Elliptic integral for exterior RN orbits}

For the bound exterior RN orbits considered here,
$P_4=x^4R$ has four real roots $x_c<x_b<\xp<\xa$.
Thus
\[
 P_4=(1-E^2)(x-x_c)(x-x_b)(x-\xp)(\xa-x).
\]
Matching the cubic and constant coefficients gives
\begin{equation}
 \begin{aligned}
 x_b+x_c&=\frac{2(\mu-E\epsp\Qb)}{1-E^2}-\xp-\xa,\\
 x_bx_c&=\frac{\Qb^2\ell^2}{(1-E^2)\xp\xa}.
 \end{aligned}
 \label{eq:quartic}
\end{equation}
These relations determine the remaining roots from
the prescribed turning points. Define
\[
 D=(\xa-x_b)(\xp-x_c),\qquad
 m_{\rm e}=\frac{(\xa-\xp)(x_b-x_c)}{D}.
\]
The substitution
\[
 \sin^2 t=\frac{(\xa-x_b)(x-\xp)}
                 {(\xa-\xp)(x-x_b)}
\]
maps $[\xp,\xa]$ to $[0,\pi/2]$ and gives
\[
 \frac{\dd x}{\sqrt{P_4(x)}}=
 \frac{2}{\sqrt{(1-E^2)D}}
 \frac{\dd t}{\sqrt{1-m_{\rm e}\sin^2t}} .
\]
Equation~\eqref{eq:angle} then becomes
\begin{equation}
 \Aps_{\Rm}+2\pi
 =\frac{4\ell}{\sqrt{(1-E^2)D}}\,\mathbf K(m_{\rm e}).
 \label{eq:elliptic}
\end{equation}
Here $m$ is the elliptic parameter in
\[
 \mathbf K(m)=\int_0^{\pi/2}\frac{\dd t}{\sqrt{1-m\sin^2t}} .
\]
As $x_b$ approaches $\xp$, the complementary parameter
$1-m_{\rm e}=(\xp-x_b)(\xa-x_c)/D$ tends to zero.
The asymptotic form $\mathbf K(m)\sim
\ln(4/\sqrt{1-m})$ then explains the logarithmic
growth of the RN advance in Eq.~\eqref{eq:log}.

We compared Eq.~\eqref{eq:elliptic} with direct
quadrature for the three cases with $Q\ne0$ in
Table~\ref{tab:ext} and the six RN orbits in
Fig.~\ref{fig:scan}. At $Q=0$, we also recovered the
Schwarzschild result for eccentric orbits~\cite{Cutler1994}. 

\section{Uniform estimates for the exterior orbit family}
\label{app:bounds}

Here we supply the field and turning-point estimates used in
Proposition~\ref{prop:near}. All bounds below hold on the full
domain in Eq.~\eqref{eq:domain}. We set $\eta=1/4$, $\mu=2$
and take $0<a\le1/24$, $a<b\le2/9$, $|\epsp|\le1/2$.
Write $\sigma=a+b$, $\Delta=b-a$ and $p=|\epsp|\eta\le1/8$.
Primes in this appendix denote $z$ derivatives. All quoted
inequalities use outward rounding. OpenAI's ChatGPT assisted in
deriving the endpoint interpolation estimate and in developing
the supplementary script \texttt{check\_bounds.py}. The script
checks the constants below using rational arithmetic. The proof
of their uniform validity uses monotonicity and the turning
equations.

\subsection{Bounds on the two fields}

Write $g=\delta f$, $D=1-H(2/z)$ and
$G(z)=\exp(-1/z^2)/\sqrt{\pi}$. Equation~\eqref{eq:tail} gives
\[
 0<D\le(z+2/z)G,\qquad D'=4G/z^4,\qquad
 0<D''=(8/z^7-16/z^5)G\le8G/z^7.
\]
Each term $z^{-j}G(z)$ used here increases with $z$ because
$2-jz^2>0$ for $j\le7$. The following upper bounds follow
by evaluating at the right endpoint $t$.
\[
\begin{array}{c|ccc}
 t & D & D' & D''\\ \hline
 2/9 & 8.36\times10^{-9} & 1.49\times10^{-6} & \text{unused}\\
 1/6 & 1.60\times10^{-15} & 6.8\times10^{-13} & 3.0\times10^{-10}
\end{array}
\]
For example, an upper bound on $G(t)$ is
$[1.772\sum_{n=0}^{120}t^{-2n}/n!]^{-1}$.
Since $\Mb/M>0.97$ and $0\le 2D-D^2\le2D$, the second
identity in Eq.~\eqref{eq:exteriortails} implies
\begin{equation}
 \begin{aligned}
 0\le g&\le2zD,\qquad 0\le g'\le2(D+zD'),\\
 |g''|&\le2(2D'+zD'')+\eta^2(4D+2zD'),\\
 |\delta\Phi|&\le\eta zD,\qquad
 \delta\Phi'=-\eta D,\qquad \delta\Phi''=-\eta D'.
 \end{aligned}
 \label{eq:gBounds}
\end{equation}
For the lower bound on $g'$, the derivative of the subtracted
term is at most $4\eta^2 zD$, smaller than $2(\Mb/M)D$.
In particular $g<3.72\times10^{-9}$ and $g'<6.8\times10^{-7}$.
Both metric functions decrease from 1 as $z$ increases and
exceed $0.55$ throughout the interval.

\subsection{Existence and control of the orbital constants}

In either model put $\Lambda=(L/M)^2=1/k$, $V=\epsp\Phi$ and
$\omega=[f(a)(1+\Lambda a^2)]^{1/2}$. Introduce
\[
 F=\frac{f(a)-f(b)}{\Delta},\qquad
 U=\frac{b^2f(b)-a^2f(a)}{\Delta},\qquad
 v=\frac{V(b)-V(a)}{\Delta}.
\]
The two turning equations imply $E=\omega+V(a)$ and
\begin{equation}
 \mathcal F(\Lambda)=\Lambda U-F+2v\omega-\Delta v^2=0 .
 \label{eq:certturn}
\end{equation}
We have $1.98<F<2.01$ since $F_{\Rm}=2-\eta^2\sigma$
and $|F_{\Gm}-F_{\Rm}|\le\|g'\|_\infty$. Also
$|v|\le p$ by Gauss's law. The explicit polynomial
\[
 U_{\Rm}=\sigma-2(a^2+ab+b^2)+\eta^2\sigma(a^2+b^2)
\]
is increasing in both endpoints since $1-4b-2a>0$.
It is bounded below by
$\sigma(1-2\sigma)$ and is less than $0.144$ at the
largest endpoints. Since
\[
0\le U_{\Gm}-U_{\Rm}
=\sigma g(b)+a^2\frac{g(b)-g(a)}{\Delta}
\le\sigma\big(\|g\|_\infty+b\|g'\|_\infty/2\big),
\]
we obtain $0.47\sigma<U<1.01\sigma$ and $U<0.15$.

For $0\le\Lambda\le5/\sigma$, $0.95<\omega<1.06$,
using $\Lambda a^2\le5a/2$. Substitution gives
$\mathcal F(11)<0<\mathcal F(5/\sigma)$. Also, for all $\Lambda\ge0$,
\[
 \frac{\dd\mathcal F}{\dd\Lambda}
 =U+\frac{v f(a)a^2}{\omega}
 \ge 0.47\sigma-\frac{pa^2}{0.95}>0 .
\]
The unique root has $\omega-\Delta v>0$, as required
before squaring the positive-energy condition. It satisfies
\begin{equation}
 k<1/11,\qquad k<0.60\sigma,\qquad
 0.90<E-\epsp\Phi_i(z)<1.10
 \label{eq:kBounds}
\end{equation}
for either potential $i$ and either fitted energy.
The second bound follows from
$k=U/(F-2v\omega+\Delta v^2)$.
For completeness $U\ge5a/3$, since the minimum of
$\sigma(1-2\sigma)$ on $[2a,19/72]$ occurs at an endpoint.
Equation~\eqref{eq:certturn} now gives $\Lambda a^2<1.38a$.
The derivative of either metric function is below $-1.98$
between $0$ and $a\le1/24$. With $f(a)\le1-1.98a$ this implies
$\omega\le1-0.30a$ and $E<1$.

\subsection{The difference after refitting}

Use $T$ from Eq.~\eqref{eq:fieldT}. Equations~\eqref{eq:gBounds}
and \eqref{eq:kBounds} give $|T|<6\times10^{-10}$, using
\[
 |T|\le(k_{\Gm}+z^2)g+2.2 k_{\Gm}p zD .
\]
The derivative of the metric term is
$-(k_{\Gm}+z^2)g'-2zg\in[-9.8\times10^{-8},0]$.
The derivative of the electric term has magnitude bounded by
$2k_{\Gm}(1.10pD+p^2 zD)<2.2\times10^{-10}$.
Thus both $\|T'\|_\infty$ and $\sup T'-\inf T'$ are below
$10^{-7}$. If $b\le1/6$, an additional differentiation gives
\[
 |T''|\le(k_{\Gm}+z^2)|g''|+4zg'+2g
       +2k_{\Gm}(2p^2D+1.10pD')<2\times10^{-11}.
\]

To control the refit, define $C_z=E_{\Gm}+E_{\Rm}-2\epsp\eta z$
and $F_z=z^2 f_{\Rm}(z)$. At $z=a,b$, the identity
$P_{\Gm}=P_{\Rm}=0$ gives
\[
 \frac{F_z}{k_{\Rm}}(k_{\Gm}-k_{\Rm})+
 C_z k_{\Gm}(E_{\Gm}-E_{\Rm})+T(z)=0 .
\]
Eliminating the energy difference yields
\begin{equation}
 |k_{\Gm}-k_{\Rm}|=k_{\Rm}
 \frac{|C_a T(b)-C_b T(a)|}{C_a F_b-C_b F_a}.
 \label{eq:refit}
\end{equation}
By Eq.~\eqref{eq:kBounds}, $1.8<C_z<2.2$ and
$|C_a-C_b|\le\Delta/4$. The denominator in Eq.~\eqref{eq:refit}
is at least $\Delta(1.8U_{\Rm}-a^2/4)>0.84\Delta\sigma$.
The numerator inside the fraction is bounded by
$\Delta(2.2\|T'\|_\infty+\|T\|_\infty/4)$. The factors of
$\Delta$ cancel, leaving
\[
 |k_{\Gm}-k_{\Rm}|<
 \frac{0.60}{0.84}
 (2.2\times10^{-7}+1.5\times10^{-10})<1.6\times10^{-7}.
\]
Since $|c|\le1/16$, Eq.~\eqref{eq:fieldB} gives
$B\le8.1\times10^{-7}$ when $b\ge1/6$, and
$B<1.01\times10^{-8}$ when $b\le1/6$. This completes
the field estimates used in Proposition~\ref{prop:near}.

\clearpage
\bibliographystyle{iopart-num}
\bibliography{references}

@article{Nicolini2006,
  author  = {Nicolini, Piero and Smailagic, Anais and Spallucci, Euro},
  title   = {Noncommutative geometry inspired {Schwarzschild} black hole},
  journal = {Phys. Lett. B},
  volume  = {632},
  pages   = {547--551},
  year    = {2006},
  doi     = {10.1016/j.physletb.2005.11.004}
}

@article{Ansoldi2007,
  author  = {Ansoldi, Stefano and Nicolini, Piero and Smailagic, Anais and Spallucci, Euro},
  title   = {Non-commutative geometry inspired charged black holes},
  journal = {Phys. Lett. B},
  volume  = {645},
  pages   = {261--266},
  year    = {2007},
  doi     = {10.1016/j.physletb.2006.12.020}
}

@article{Spallucci2009,
  author  = {Spallucci, Euro and Smailagic, Anais and Nicolini, Piero},
  title   = {Non-commutative geometry inspired higher-dimensional charged black holes},
  journal = {Phys. Lett. B},
  volume  = {670},
  pages   = {449--454},
  year    = {2009},
  doi     = {10.1016/j.physletb.2008.11.030}
}

@article{Ding2011,
  author  = {Ding, Chikun and Jing, Jiliang},
  title   = {Probing spacetime noncommutative constant via charged astrophysical black hole lensing},
  journal = {J. High Energy Phys.},
  volume  = {10},
  pages   = {052},
  year    = {2011},
  doi     = {10.1007/JHEP10(2011)052}
}

@article{Xi2024,
  author  = {Xi, Zihan and Wu, Chen and Guo, Wenjun},
  title   = {Geodesic structure of a noncommutative black hole},
  journal = {Int. J. Theor. Phys.},
  volume  = {63},
  pages   = {298},
  year    = {2024},
  doi     = {10.1007/s10773-024-05824-3}
}

@article{Bhar2015,
  number  = {1},
  author  = {Bhar, Piyali and Rahaman, Farook and Biswas, Ritabrata and Mondal, U. F.},
  title   = {Particles and scalar waves in noncommutative charged black hole spacetime},
  journal = {Commun. Theor. Phys.},
  volume  = {64},
  pages   = {1--8},
  year    = {2015},
  doi     = {10.1088/0253-6102/64/1/1}
}

@article{Grunau2011,
  number  = {4},
  author  = {Grunau, Saskia and Kagramanova, Valeria},
  title   = {Geodesics of electrically and magnetically charged test particles in the {Reissner--Nordstr{\"o}m} space-time: Analytical solutions},
  journal = {Phys. Rev. D},
  volume  = {83},
  pages   = {044009},
  year    = {2011},
  doi     = {10.1103/PhysRevD.83.044009}
}

@article{Schroven2021,
  number  = {2},
  author  = {Schroven, Kris and Grunau, Saskia},
  title   = {Innermost stable circular orbit of charged particles in {Reissner--Nordstr{\"o}m}, {Kerr--Newman}, and {Kerr--Sen} spacetimes},
  journal = {Phys. Rev. D},
  volume  = {103},
  pages   = {024016},
  year    = {2021},
  doi     = {10.1103/PhysRevD.103.024016}
}

@article{Cutler1994,
  number  = {6},
  author  = {Cutler, Curt and Kennefick, Daniel and Poisson, Eric},
  title   = {Gravitational radiation reaction for bound motion around a {Schwarzschild} black hole},
  journal = {Phys. Rev. D},
  volume  = {50},
  pages   = {3816--3835},
  year    = {1994},
  doi     = {10.1103/PhysRevD.50.3816}
}

@article{NozariAkhshabi2007,
  author  = {Nozari, Kourosh and Akhshabi, Siamak},
  title   = {Orbits of particles in noncommutative {Schwarzschild} spacetime},
  journal = {EPL},
  volume  = {80},
  pages   = {20002},
  year    = {2007},
  doi     = {10.1209/0295-5075/80/20002}
}

@article{MisraLevin2010,
  number  = {8},
  author  = {Misra, Vedant and Levin, Janna},
  title   = {Rational orbits around charged black holes},
  journal = {Phys. Rev. D},
  volume  = {82},
  pages   = {083001},
  year    = {2010},
  doi     = {10.1103/PhysRevD.82.083001}
}

@article{WangJia2024,
  number  = {8},
  author  = {Wang, Qianchuan and Jia, Junji},
  title   = {Periapsis shift in spherically symmetric spacetimes and effects of electric interactions},
  journal = {Chin. Phys. C},
  volume  = {48},
  pages   = {085103},
  year    = {2024},
  doi     = {10.1088/1674-1137/ad4018}
}

@article{Alkac2026,
  author        = {Alka{\c{c}}, G{\"o}khan and Mesta, Murat and {\"U}nal, G{\"o}n{\"u}l},
  title         = {On the Consistency of Non-commutative Geometry Inspired
                   {Reissner--Nordstr{\"o}m} Black Hole Solution},
  journal       = {Int. J. Theor. Phys.},
  volume        = {65},
  pages         = {333},
  year          = {2026},
  doi           = {10.1007/s10773-026-06526-8},
  eprint        = {2507.16780},
  archivePrefix = {arXiv},
  primaryClass  = {gr-qc}
}

@article{Drasco2006,
  author={Drasco, Steve and Hughes, Scott A.},
  title={Gravitational wave snapshots of generic extreme mass ratio inspirals},
  journal={Phys. Rev. D}, volume={73}, number={2}, pages={024027}, year={2006},
  doi={10.1103/PhysRevD.73.024027}
}

@misc{LISA2024,
  author={Colpi, Monica and Danzmann, Karsten and Hewitson, Martin and others},
  title={{LISA} Definition Study Report},
  year={2024}, eprint={2402.07571}, archivePrefix={arXiv}
}

@article{Gong2019,
  author={Gong, Yi and Cao, Zhoujian and Gao, He and Zhang, Bing},
  title={On neutralization of charged black holes},
  journal={Mon. Not. R. Astron. Soc.}, volume={488}, number={2},
  pages={2722--2731}, year={2019}, doi={10.1093/mnras/stz1904}
}

@article{OShaughnessy2003,
  author={O'Shaughnessy, R.},
  title={Transition from inspiral to plunge for eccentric equatorial {Kerr} orbits},
  journal={Phys. Rev. D}, volume={67}, number={4},
  pages={044004}, year={2003}, doi={10.1103/PhysRevD.67.044004}
}

@article{Zhu2018,
  author={Zhu, Ruomin and Osburn, Thomas},
  title={Inspirals into a charged black hole},
  journal={Phys. Rev. D}, volume={97}, number={10}, pages={104058},
  year={2018}, doi={10.1103/PhysRevD.97.104058}
}

@article{Zi2023,
  author={Zi, Tieguang and Zhou, Ziqi and Wang, Hai-Tian and Li, Peng-Cheng and Zhang, Jian-dong and Chen, Bin},
  title={Analytic kludge waveforms for extreme-mass-ratio inspirals of a charged object around a {Kerr--Newman} black hole},
  journal={Phys. Rev. D}, volume={107}, number={2}, pages={023005},
  year={2023}, doi={10.1103/PhysRevD.107.023005}
}

@article{Lindblom2008,
  author={Lindblom, Lee and Owen, Benjamin J. and Brown, Duncan A.},
  title={Model waveform accuracy standards for gravitational wave data analysis},
  journal={Phys. Rev. D}, volume={78}, number={12}, pages={124020},
  year={2008}, doi={10.1103/PhysRevD.78.124020}
}

@article{Israel1967,
  author = {Israel, Werner}, title = {Event Horizons in Static Vacuum Space-Times},
  journal = {Phys. Rev.}, volume = {164}, pages = {1776--1779},
  year = {1967}, doi = {10.1103/PhysRev.164.1776}
}

@article{Israel1968,
  author = {Israel, Werner}, title = {Event horizons in static electrovac space-times},
  journal = {Commun. Math. Phys.}, volume = {8}, pages = {245--260},
  year = {1968}, doi = {10.1007/BF01645859}
}

@article{Carter1971,
  author = {Carter, Brandon}, title = {Axisymmetric Black Hole Has Only Two Degrees of Freedom},
  journal = {Phys. Rev. Lett.}, volume = {26}, pages = {331--333},
  year = {1971}, doi = {10.1103/PhysRevLett.26.331}
}

@article{Robinson1975,
  author = {Robinson, D. C.}, title = {Uniqueness of the {Kerr} Black Hole},
  journal = {Phys. Rev. Lett.}, volume = {34}, pages = {905--906},
  year = {1975}, doi = {10.1103/PhysRevLett.34.905}
}

@article{Chrusciel2012,
  author = {Chru{\'s}ciel, Piotr T. and {Lopes Costa}, Jo{\~a}o and Heusler, Markus},
  title = {Stationary Black Holes: Uniqueness and Beyond},
  journal = {Living Rev. Relativ.}, volume = {15}, pages = {7},
  year = {2012}, doi = {10.12942/lrr-2012-7}
}

@article{Babak2017,
  author = {Babak, Stanislav and Gair, Jonathan and Sesana, Alberto and
  Barausse, Enrico and Sopuerta, Carlos F. and Berry, Christopher P. L.
  and Berti, Emanuele and Amaro-Seoane, Pau and Petiteau, Antoine and Klein, Antoine},
  title = {Science with the space-based interferometer {LISA}. {V}. Extreme mass-ratio inspirals},
  journal = {Phys. Rev. D}, volume = {95}, pages = {103012},
  year = {2017}, doi = {10.1103/PhysRevD.95.103012}
}

\end{document}